\documentclass[aps,prd,reprint,twocolumn,superscriptaddress,longbibliography,nofootinbib,floatfix,showpacs]{revtex4-2}

\usepackage{graphicx}
\usepackage{amsmath,amssymb,amsfonts}
\usepackage{hyperref}
\usepackage{slashed}
\usepackage{bm}
\usepackage[usenames]{color}
\usepackage[T1]{fontenc} \usepackage[latin1]{inputenc}

\usepackage{listings}
\usepackage[scaled=0.85]{inconsolata}  % Optional: better monospaced font

\newcommand{\be}{\begin{equation}}
\newcommand{\ee}{\end{equation}}
\newcommand{\ud}{\mathrm{d}}

\newcommand{\LCm}{{\scriptscriptstyle -}} 
\newcommand{\LCp}{{\scriptscriptstyle +}}
\newcommand{\LCpm}{{\scriptscriptstyle\pm}}
\newcommand{\LCmp}{{\scriptscriptstyle\mp}}
\newcommand{\LCperp}{{\scriptscriptstyle \perp}}

\begin{document}

\title{Scattered wave functions for nonperturbative pair production in multidimensional backgrounds, on the light front, beyond plane waves}

\author{Greger Torgrimsson}
\email{greger.torgrimsson@umu.se}
\affiliation{Department of Physics, Ume{\aa} University, SE-901 87 Ume{\aa}, Sweden}

\begin{abstract}

We show how to calculate the probability of nonperturbative pair production in electromagnetic background fields that depend on more than one spacetime coordinate, $F_{\mu\nu}(t,x,y,z)$, by solving the Dirac equation in lightfront coordinates, $x^\LCpm=t\pm z$. We begin with spontaneous (Schwinger) pair production, but the main motivation is to treat high-energy particles passing through the background field, leading e.g. to stimulated (nonlinear Breit-Wheeler) pair production. To zeroth order in a high-energy expansion, one can use Volkov solutions to the Dirac equation in a background plane wave, $F_{\mu\nu}(t+z)$. Our approach allows one to go beyond this plane-wave approximation.     

\end{abstract}

\maketitle

\section{Introduction}

Over the years, many authors have observed that high-energy particles effectively see quite general background fields as some types of plane wave and that the corresponding solutions to the Dirac equation can be approximated by Volkov-like wave functions~\cite{Blankenbecler:1987rg,Akhiezer:1993cj,DiPiazza:2013vra,DiPiazza:2016maj}. The most general version of this approximation seems to be what is usually referred to as the Baier-Katkov method, which is reviewed in~\cite{Baier:1998vh}. We can think of this approximation as the leading term in a high-energy expansion.  
It is also known that light-front coordinates can simplify the treatment of such high-energy problems~\cite{Kogut:1969xa,Bjorken:1970ah}. 

The plane-wave approximation forms the basis of almost all studies of high-energy particles interacting with strong background fields~\cite{DiPiazza:2011tq,Gonoskov:2021hwf,Fedotov:2022ely}.
In this paper we take a step beyond this plane-wave approximation. Our approach is based on the scattered-wave-function (SWF) methods developed in~\cite{Torgrimsson:2025pao,Torgrimsson:2025ihd}, in which the Dirac equation,
\be
(i\slashed{D}-1)\psi=0
\qquad
D_\mu = \partial_\mu + iA_\mu \;,
\ee
is solved without approximation by splitting the full wave function into a simple background wave and nontrivial scattered wave function,
\be
\psi=\psi_{\rm back}+\psi_{\rm scat} 
\qquad
\psi_{\rm back}\propto e^{\pm ipx} \;.
\ee
In~\cite{Torgrimsson:2025pao,Torgrimsson:2025ihd} we used the instant form~\cite{RevModPhys.21.392}, i.e. we used ordinary time $t$ as the evolution parameter. In~\cite{Torgrimsson:2025ihd}, we applied this method to nonlinear Breit-Wheeler pair production (BW), $\gamma\to e^\LCp e^\LCm$, for a photon with moderately high energy. However, in the instant form, very high energy particles would lead to large factors in the equations to solve, which lead to rapidly varying functions that are difficult to handle numerically.
In this paper we will use the light-front form~\cite{RevModPhys.21.392} and show how to change variables such that these large factors no longer cause numerical problems. 

We use units with $c=\hbar=m=1$, where $m$ is the fermion mass, and we absorb a factor of the charge into the (electromagnetic) EM background field, $eA_\mu\to A_\mu$. The field tensor is given by $F_{\mu\nu}=\partial_\mu A_\nu-\partial_\nu A_\mu$, and we use the mostly minus convention for the metric, $\eta_{\mu\nu}=\text{diag.}(1,-1,-1,-1)$.

\section{Background}

We assume that the gauge field goes to zero in all asymptotic directions, $A_\mu\to0$ for $|x^\mu|\to\infty$.
We are looking for solutions of the Dirac equation that are either plane waves in the asymptotic future,
\be\label{outStates}
\begin{split}
\lim_{t\to+\infty}U_{\rm out}(s,{\bf p},x)&=u_s({\bf p})e^{-ipx}\\
\lim_{t\to+\infty}V_{\rm out}(s,{\bf p},x)&=v_s({\bf p})e^{ipx} \;,
\end{split}
\ee
or plane waves in the asymptotic past,
\be\label{inStates}
\begin{split}
\lim_{t\to-\infty}U_{\rm in}(s,{\bf p},x)&=u_s({\bf p})e^{-ipx}\\
\lim_{t\to-\infty}V_{\rm in}(s,{\bf p},x)&=v_s({\bf p})e^{ipx} \;,
\end{split}
\ee
where 
\be\label{freeSpinorEq}
\begin{split}
&(\slashed{p}-1)u({\bf p})=(\slashed{p}+1)v({\bf p})=0 \\
&u^\dagger_ru_s=
v^\dagger_rv_s=\mathcal{N}\delta_{rs} 
\qquad
u^\dagger_r({\bf p})v_s(-{\bf p})=0
\;.
\end{split}
\ee
Previously, when working in the instant form, we have chosen the normalization as $\mathcal{N}=1$, but when working with Lorentz boosts and the light-front form, it can be more convenient to choose 
\be\label{Lorentz_inv_norm}
\mathcal{N}=2p_0:\qquad \bar{u}_r u_s=2\delta_{rs} \;.  
\ee

The inner product of two Dirac wave functions is given by an integral over a 3D hypersurface, $S(x^\mu)=0$,
\be\label{inner_product_d}
(\psi|\psi')=\int_S\ud\sigma_\mu\sqrt{g}\bar{\psi}\gamma^\mu\psi' \;.
\ee
where $\bar{\psi}=\psi^\dagger\gamma^{\hat{0}}$ and the surface element can be written as
\be
\ud\sigma_\mu=\ud^4x\delta(S)\partial_\mu S \;.
\ee
See Appendix~\ref{Transformations section} for the conventions used for curved space time. In this paper we will only use two special cases.
In the instant form, we have
\be\label{inner_product_IF}
(\psi|\psi')=\int\ud^3{\bf x}\psi^\dagger\psi' \;.
\ee
We will return to the inner product in the light-front form below.

The expectation values for the number of electrons or positrons in a state $m$ are given by~\cite{unstableVacuumBook}
\be\label{Nem}
\begin{split}
N_{e^\LCm}(m)&={}_{\rm in}\langle0|a_{\rm out}^\dagger(m)a_{\rm out}(m)|0\rangle_{\rm in}\\
&=\sum_n{}_m(U_{\rm out}|V_{\rm in})_{nn}(V_{\rm in}|U_{\rm out})_m \\
N_{e^\LCp}(m)&={}_{\rm in}\langle0|b_{\rm out}^\dagger(m)b_{\rm out}(m)|0\rangle_{\rm in}\\
&=\sum_n{}_m(V_{\rm out}|U_{\rm in})_{nn}(U_{\rm in}|V_{\rm out})_m \;,
\end{split}
\ee
and the expectation value for an electron in state $m$ and a positron in state $n$ is given by~\cite{Torgrimsson:2025pao}
\be
\begin{split}
N_{e^\LCm e^\LCp}(m,n)&={}_{\rm in}\langle0|a_{\rm out}^\dagger(m)a_{\rm out}(m)b_{\rm out}^\dagger(n)b_{\rm out}(n)|0\rangle_{\rm in}\\
&=N_{e^\LCm}(m)N_{e^\LCp}(n)+N_1(m,n) \;,
\end{split}
\ee
where $N_1$ gives the nontrivial particle-antiparticle correlation
\be\label{N1}
\begin{split}
N_1&=\Big|\sum_l{}_m(U_{\rm out}|U_{\rm in})_{ll}(U_{\rm in}|V_{\rm out})_n\Big|^2\\
&=\Big|\sum_l{}_m(U_{\rm out}|V_{\rm in})_{ll}(V_{\rm in}|V_{\rm out})_n\Big|^2 \;.
\end{split}
\ee
The sum over states is given by
\be\label{sum_over_states}
\sum_l|U_{\rm in})_{ll}(U_{\rm in}|=\int\frac{\ud^3{\bf k}}{(2\pi)^3\mathcal{N}}\sum_{s=\uparrow,\downarrow}|U_{\rm in}(s,{\bf k}))(U_{\rm in}(s,{\bf k})| \;.
\ee

Different types of particle-antiparticle correlation functions have recently been studied in~\cite{Gong:2026uup,Wei:2026kxb}. The momentum correlation given by~\eqref{N1}, and the corresponding correlation function for nonlinear Breit-Wheeler pair production, have been compared in~\cite{Torgrimsson:2025pao,Torgrimsson:2025ihd} against the results obained with the open-worldline-instanton approximation developed in~\cite{DegliEsposti:2022yqw,DegliEsposti:2023qqu,DegliEsposti:2023fbv,DegliEsposti:2024upq}.

% When dealing with the correlation function, we use the following notation for the electron and positron momenta,
% \be
% \begin{aligned}
% &\text{electron}: \quad& {\bf p}&=-{\bf P}+\frac{\bm\Delta}{2} \\
% &\text{positron}: \quad& {\bf q}&={\bf P}+\frac{\bm\Delta}{2} \;.
% \end{aligned}
% \ee

We split the wave function into a background and a scattered wave~\cite{Torgrimsson:2025pao},
\be
\psi=\psi_{\rm back}+\psi_{\rm scat} \;,
\ee
where the background wave is a solution of  
\be
\begin{split}
&(i\slashed{D}_{\rm back}-1)\psi_{\rm back}=0 \\
& D_{\rm back}^\mu=\partial^\mu+iA_{\rm back}^\mu \;,
\end{split}
\ee
where $A_{\rm back}^\mu$ is a simpler field. If we choose $A_{\rm back}^\mu=0$ as in~\cite{Torgrimsson:2025pao} then $\psi_{\rm back}=U_{\rm back}$ or $\psi_{\rm back}=V_{\rm back}$, where
\be\label{back_free}
\begin{split}
U_{\rm back}(s,{\bf p},x)&=u_s({\bf p})e^{-ipx}\\
V_{\rm back}(s,{\bf q},x)&=v_s({\bf q})e^{iqx} \;.
\end{split}
\ee

The scattered wave is obtained by numerically solving an inhomogenous Dirac equation with the background wave serving as a source,
\be
\begin{split}
&(i\slashed{D}-1)\psi_{\rm scat}=-(i\slashed{D}-1)\psi_{\rm back}=(\slashed{A}-\slashed{A}_{\rm back})\psi_{\rm back} \\
&\lim_{t\to\infty}\psi_{\rm scat}^{\rm out}=0
\qquad
\lim_{t\to-\infty}\psi_{\rm scat}^{\rm in}=0
\;.
\end{split}
\ee

If the background  field is (approximately) zero outside a finite interior region $\mathcal{I}$, 
\be
A_\mu\approx0
\qquad
|x^\mu|>R \;,
\ee 
then $\psi_{\rm scat}^{\rm out}$ is only nonzero in the causal past of $\mathcal{R}$, i.e. inside a past light cone
\be
\sqrt{x^2+y^2+z^2}<L(-t+t_0)
\ee
for some constants $L$ and $t_0$.

\section{SWF on the light front}

We define lightfront coordinates for an arbitrary vector $v^\mu$ as
\be
v^\LCpm=v^0\pm v^3=2v_{\scriptscriptstyle\mp}
\qquad
v^\LCperp=(v^1,v^2) \;.
\ee
With the projection matrices
\be
\Lambda_\LCpm=\gamma_\LCpm\gamma_\LCmp=\frac{1}{2}(1\pm\gamma^0\gamma^3) 
\ee
one can split the Dirac field into two parts~\cite{Kogut:1969xa,Bjorken:1970ah,Brodsky:1997de,Zhao:2013cma}
\be
\psi=\psi_\LCp+\psi_\LCm
\qquad \psi_\LCpm=\Lambda_\LCpm\psi
\;.
\ee
To simplify the appearance of the Dirac equation, we introduce $\tilde{\psi}_\LCm$ defined as
\be
\tilde{\psi}_\LCm=\gamma_\LCp\psi\LCm
\qquad
\psi_\LCm=\gamma_\LCm\tilde{\psi}_\LCm
\;.
\ee
Assuming flat space for simplicity, so that $D_\mu$ does not contain any gamma matrices, the Dirac equation becomes
\be\label{Dirac_phi_varphi}
\begin{split}
iD_\LCp\psi_\LCp&=\frac{1}{2}(1+\gamma^\LCperp iD_\LCperp)\tilde{\psi}_\LCm \\
iD_\LCm\tilde{\psi}_\LCm&=\frac{1}{2}(1-\gamma^\LCperp iD_\LCperp)\psi_\LCp \;.
\end{split}
\ee

Up to this point, the derivation is basically the same as that in the appendix of~\cite{Zhao:2013cma}, except that we have not assumed a light-front gauge, $A_\LCp=0$ or $A_\LCm=0$, and~\cite{Zhao:2013cma} considered both a classical background field and a quantized photon field, while we only consider a background field. The light-front formalism is particularly natural for fields that only depend on light-front time $x^\LCp$. However, the goal of the following is to develop this method so that it can be used for backgrounds that depend on the other coordinates too. A central feature within this formalism is that the Dirac equation has split into one equation with $\partial_\LCp$ but no $\partial_\LCm$, and a second equation with $\partial_\LCm$ but no $\partial_\LCp$. 

To simplify the notation, we will use neither the Dirac nor the chiral representation of the gamma matrices, but instead
\be
\begin{aligned}
\gamma^0&=
\begin{pmatrix}
0&1\\1&0
\end{pmatrix}
\qquad
&\gamma^3&=
\begin{pmatrix}
0&-1\\1&0
\end{pmatrix}
\\
\gamma^1&=
\begin{pmatrix}
i\sigma_1&0\\0&-i\sigma_1
\end{pmatrix}
\qquad
&\gamma^2&=
\begin{pmatrix}
i\sigma_2&0\\0&-i\sigma_2
\end{pmatrix}
\;,
\end{aligned}
\ee
where $\sigma_i$ are the usual Pauli matrices,
\be
\sigma_1=\begin{pmatrix}
    0&1\\1&0
\end{pmatrix}
\quad
\sigma_2=\begin{pmatrix}
    0&-i\\ i&0
\end{pmatrix}
\quad
\sigma_3=\begin{pmatrix}
    1&0\\0&-1 
\end{pmatrix} 
\;.
\ee
The projection matrices become
\be
\begin{aligned}
\Lambda_\LCp&=
\begin{pmatrix}
    1&0\\0&0
\end{pmatrix}
\qquad&
\Lambda_\LCm&=
\begin{pmatrix}
    0&0\\0&1
\end{pmatrix}
\\
\gamma_\LCp&=
\begin{pmatrix}
    0&1\\0&0
\end{pmatrix}
\qquad&
\gamma_\LCm&=
\begin{pmatrix}
    0&0\\1&0
\end{pmatrix}
\end{aligned}
\;,
\ee
so the four components of the spinor $\psi=(\psi_1,\psi_2,\psi_3,\psi_4)$ are split as
\be\label{psi00}
\begin{split}
\psi_\LCp&=(\psi_1,\psi_2,0,0) \\
\psi_\LCm&=(0,0,\psi_3,\psi_4)
\qquad
\tilde{\psi}_\LCm=(\psi_3,\psi_4,0,0) \;.
\end{split}
\ee
Since the gamma matrices appearing in~\eqref{Dirac_phi_varphi} are block diagonal, the last two components of~\eqref{Dirac_phi_varphi} are identically zero. We therefore omit these components by defining 2D spinors as
\be\label{phi_varphi_def}
\phi=(\psi_1,\psi_2)
\qquad
\varphi=(\psi_3,\psi_4) \;,
\ee
so that the Dirac equation~\eqref{Dirac_phi_varphi} becomes
\be\label{Dirac_phi_varphi_2}
\begin{split}
iD_\LCp\phi&=\frac{1}{2}(1-\sigma_\LCperp D_\LCperp)\varphi \\
iD_\LCm\varphi&=\frac{1}{2}(1+\sigma_\LCperp D_\LCperp)\phi \;.
\end{split}
\ee

\subsection{Inner products on different space-time surfaces}

Consider a typical inner product that appears in the computation of the expectation values~\eqref{Nem} or~\eqref{N1},
\be
(V_{\rm in}|U_{\rm out}) = (V_{\rm in}|U_{\rm back}) + (V_{\rm in}|U_{\rm scat}) \;.
\ee
Since both $V_{\rm in}$ and $U_{\rm out}$ are solutions to the Dirac equation everywhere in spacetime, $(V_{\rm in}|U_{\rm out})$ can be evaluated at any $t=\text{const.}$ surface, or any curved surface that is continuously deformable to a constant $t$ surface. 
By choosing a $t=t_{\rm min}$ surface $S$ with $t_{\rm min}$ chosen so that $A_\mu\approx0$ for $t<t_{\rm min}$, we have $V_{\rm in}=V_{\rm back}$ on $S$ and hence
\be
(V_{\rm in}|U_{\rm back})=(V_{\rm back}|U_{\rm back})=0
\ee
and
\be
(V_{\rm in}|U_{\rm out}) = (V_{\rm in}|U_{\rm scat})\;.
\ee
Since $U_{\rm scat}$ has a finite spatial support for any finite value of $t$, we can write the inner product as
\be\label{inner_phi_varphi}
(\psi,\psi')=\int\ud^2x^\LCperp\int_{z_{\rm min}}^{z_{\rm max}}\ud z(\phi^\dagger\phi'+\varphi^\dagger\varphi')\Big|_{t=t_0}    \;,
\ee
where $\psi=V_{\rm in}$ and $\psi'=U_{\rm scat}$ and where $U_{\rm scat}\approx0$ beyond some finite limits, $z<z_{\rm min}$ and $z>z_{\rm max}$.

The form~\eqref{inner_phi_varphi} is convenient in the instant form, but in the light-front form it is more natural to work with surfaces of constant $x^\LCp$ or constant $x^\LCm$.
However, a key difference is that the single $t=t_{\rm min}$ surface translates into two light-front surfaces: a constant $x^\LCp$ surface joined by a constant $x^\LCm$ surface, defined as
\be
\begin{aligned}
S_\LCp:&\qquad
x^\LCp=x^\LCp_{\rm min}
\qquad
x^\LCm_{\rm min}\leq x^\LCm\leq x^\LCm_{\rm max} \\
S_\LCm:&\qquad
x^\LCm=x^\LCm_{\rm min}
\qquad
x^\LCp_{\rm min}\leq x^\LCp\leq x^\LCp_{\rm max} \;,
\end{aligned}
\ee
which splits the inner products into two parts,
\be\label{inner_plus_minus}
(\psi,\psi')=(\psi,\psi')_\LCp + (\psi,\psi')_\LCm \;,
\ee
where the first part only involves the components obtained by projecting with $\Lambda_\LCp$, 
\be\label{inner_on_plus}
(\psi,\psi')_\LCp=\int_{S_\LCp}\ud^3 x^{\LCperp,\LCm}\frac{1}{2}\bar{\psi}\gamma^\LCp\psi'
=\int_{S_\LCp}\ud^3 x^{\LCperp,\LCm}\phi^\dagger\phi' \;,   
\ee
and the second part only involves the components obtained by projecting with $\Lambda_\LCm$,
\be\label{inner_on_minus}
(\psi,\psi')_\LCm=\int_{S_\LCm}\ud^3 x^{\LCperp,\LCp}\frac{1}{2}\bar{\psi}\gamma^\LCm\psi'
=\int_{S_\LCm}\ud^3 x^{\LCperp,\LCp}\varphi^\dagger\varphi'    \;.
\ee

That we have to work on both a constant $x^\LCp$ and a constant $x^\LCm$ surface is consistent with what was discovered in~\cite{Tomaras:2000ag,Tomaras:2001vs} for pair production in electric fields of the form $E_3(x^\LCp)$\footnote{See~\cite{Ilderton:2014mla} for a different approach to pair production by such fields.}. This wedge-shaped surface is something we have to deal with in our numerical approach to multidimensional fields too.

In the light-front form we choose the normalization~\eqref{Lorentz_inv_norm}, so that the sum over states~\eqref{sum_over_states} can be directly expressed in terms of the Lorentz-invariant integration measure,
\be\label{Lorentz_inv_measure}
\begin{split}
\int\ud^3\tilde{k}:&=\int\frac{\ud^3{\bf k}}{(2\pi)^3 2k_0} \\
&=\int_{-\infty}^\infty\frac{\ud^2 k_\LCperp}{(2\pi)^2}\int_0^\infty\frac{\ud k_\LCm}{2\pi 2k_\LCm} \\
&=\int_{-\infty}^\infty\frac{\ud^2 k_\LCperp}{(2\pi)^2}\int_0^\infty\frac{\ud k_\LCp}{2\pi 2k_\LCp} \;.
\end{split}
\ee

The $\phi$ and $\varphi$ parts of the free spinors~\eqref{freeSpinorEq} can be expressed as
\be\label{w_rho_lambda}
\begin{split}
w_\phi(p)&=\sqrt{2p_\LCm}\left(\cos\frac{\rho}{2},e^{i\lambda}\sin\frac{\rho}{2}\right) \\
w_\varphi(p)&=\frac{\epsilon}{2p_\LCm}\left(1-\epsilon ip_\LCperp\sigma_\LCperp\right)w_\phi(p) \;,
\end{split}
\ee
where $\epsilon=+$ for $w=u$ and $\epsilon=-$ for $w=v$. $\rho$ and $\lambda$ are arbitrary real parameters. We can choose $\rho=(0,\pi)$ and $\lambda=0$ as a spin basis.

\subsection{Boosting away high energies}\label{Rescaling in front form}

We write the background in terms of an $\mathcal{O}(1)$ function $f$ as
\be
A_\mu(x^\LCp,x^\LCm,x,y)=a_0 f_\mu(\omega_\LCp x^\LCp,\omega_\LCm x^\LCm,\omega_1x,\omega_2 y) \;.
\ee
We assume that the frequencies are small but that $a_0=\mathcal{O}(1)$.
While we could use some of the following ideas to derive numerically convenient light-front formulas for the Schwinger-pair-production probabilities, $N_{e^\LCpm}$ and $N_1$, we are mostly interested in using the light-front form for processes in which the initial state contains a particle with high energy. As one such example, we focus on nonlinear Breit-Wheeler pair production, but similar ideas can be applied to nonlinear Compton scattering too. 

We denote the photon momentum and polarization vector $l_\mu$ and $\epsilon_\mu$, and the electron and positron momenta by $p_\mu$ and $q_\mu$.
The probability amplitude is given by
\be\label{M_BW}
M=\int\ud^4x\,\bar{U}_{\rm out}\slashed{\epsilon}e^{-ilx}V_{\rm out} \;.
\ee

Assume we have already rotated the coordinates so that the particles have large momentum along the positive $z$ axis in the lab frame,
\be
Q^3\approx Q^0\gg1 \;,
\ee
where $Q^\mu$ is the momentum of any of the particles,
or in terms of light-front coordinates
\be
Q_\LCp=\frac{m_Q^2+Q_\LCperp^2}{4Q_\LCm}\ll\sqrt{Q_\LCperp^2}\ll Q_\LCm\approx Q_0 \;,
\ee
where $m_Q=0$ for photons and $m_Q=1$ for fermions.
To avoid large factors in numerical computations, we boost along the large-momentum axis using~\eqref{B_mu_nu} with
\be
B^\mu=(B^0,0,0,B^3)
\qquad
B^\LCp=B^0+B^3=\mathcal{O}(Q_0) \;.
\ee
In lightfront variables, the boost becomes a simple rescaling of the components of a vector $v^\mu$ as
\be
\tilde{v}^\LCp=\frac{v^\LCp}{B^\LCp}
\qquad
\tilde{v}^\LCm=B^\LCp v^\LCm
\qquad
\tilde{v}^\LCperp=v^\LCperp \;.
\ee
Thus, a boost with $B^\LCp=\mathcal{O}(Q^\LCp)$ makes the momenta $\mathcal{O}(1)$,
\be
\tilde{Q}^\LCp=\mathcal{O}(1)
\qquad
\tilde{Q}^\LCm=\mathcal{O}(1/\tilde{Q}^\LCp)=\mathcal{O}(1) \;.
\ee

The arguments of the background field transform as
\be
\begin{split}
&f(\omega_\LCp x^\LCp,\omega_\LCm x^\LCm,\omega_1x,\omega_2 y) \\
=&f\left(\tilde{\omega}_\LCp\tilde{x}^\LCp,\tilde{\omega}_\LCm\tilde{x}^\LCm,\tilde{\omega}_1\tilde{x},\tilde{\omega}_2\tilde{y}\right) \;,
\end{split}
\ee
with boosted frequencies given by
\be
\tilde{\omega}_\LCp = \omega_\LCp B^\LCp
\qquad
\tilde{\omega}_\LCperp=\omega_\LCperp
\qquad
\tilde{\omega}_\LCm=\frac{\omega_\LCm}{B^\LCp} \;.
\ee
If we assume that the lab-frame frequencies are on the same order of magnitude, $\omega_\LCp\sim\omega_\LCm\sim\omega_\LCperp$, then
with $B^\LCp\sim Q_0\gg1$ we find a hierarchy of frequency scales
\be\label{frequency_hierarchy_tilde}
\omega_\LCp B^\LCp\gg\omega_\LCperp\gg\frac{\omega_\LCm}{B^\LCp} \;,
\ee
so a high-energy particle sees a background field that varies slowly in the transverse directions and even slower in the $\tilde{x}^\LCm$ direction.

Upon boosting the gauge potential we have $\tilde{A}_\LCp=B^\LCp A_\LCp$, which, unless the unboosted $A_\LCp$ is small, would be large. Since the goal is to remove all large and numerically inconvenient factors, we first make a gauge transformation  
\be
A'_\mu=A_\mu-\partial_\mu\lambda
\qquad
\lambda=\int^{x^\LCp}\ud u\,A_\LCp(u,x^\LCperp,x^\LCm) \;,
\ee
so that $A'_\LCp=0$. Boosting the new gauge potential then does not lead to any large factors,
\be\label{gauge_tilde_prime}
\tilde{A}_\LCp=B^\LCp A'_\LCp=0
\qquad
\tilde{A}_\LCm=\frac{A'_\LCm}{B^\LCp}
\qquad
\tilde{A}_\LCperp=A'_\LCperp \;.
\ee

As an example, consider
\be\label{A0_Gauss}
A_0=a_0\exp(-\omega^2[t^2+x^2+y^2+z^2])
\qquad
A_i=0 \;.
\ee
Then
\be
\lambda=\frac{a_0}{2\omega}\sqrt{\frac{\pi}{2}}\text{erf}\left(\frac{\omega x^\LCp}{\sqrt{2}}\right)\exp\left(-\omega^2\left[\frac{(x^\LCm)^2}{2}+x^2+y^2\right]\right)
\ee
and
\be
A'_\LCp=0
\quad
A'_\LCperp=2\omega^2 x^\LCperp\lambda
\quad
A'_\LCm=\frac{A_0}{2}+\omega^2 x^\LCm\lambda \;.
\ee
Notice that in the original gauge~\eqref{A0_Gauss}, $A_\mu\to0$ in all asymptotic directions, but after the gauge transformation we have
\be
A'_\mu(x^\LCp\to\pm\infty,0,0,0)\ne 0 \;.
\ee

\subsection{Rescaling away small frequencies}

From now on, we will assume that the system has already been boosted to a frame where all the momenta are $\mathcal{O}(1)$, and that a gauge has been chosen such that no component of the boosted $A_\mu$ is large. We will also refer to the boosted parameters without tildes, e.g. $\tilde{\omega}_\mu\to \omega_\mu$. The main takeaway from the previous subsection is the motivation to consider a hierarchy of frequencies~\eqref{frequency_hierarchy_tilde},
\be\label{frequency_hierarchy}
\omega_\LCm\ll\omega_\LCperp\ll\omega_\LCp \;.
\ee
We will therefore develop our approach so that it can accommodate~\eqref{frequency_hierarchy}, while deriving most of our results without assuming it. 

We begin by rescaling the coordinates as
\be\label{LF_rescale}
x^\LCp=\frac{\hat{x}^\LCp}{\omega_\LCp}
\quad
x=\frac{\hat{x}}{\omega_1}
\quad
y=\frac{\hat{y}}{\omega_2}
\quad
x^\LCm=\frac{\hat{x}^\LCm}{\omega_\LCm}
\ee
so that the arguments of the background field become $\mathcal{O}(1)$,
$f(\hat{x}^\LCp,\hat{x}^\LCm,\hat{x},\hat{y})$. Additionally, we also factor out the rapidly varying part of the wave functions as
\be\label{psi_hat_LF}
\begin{split}
U_p(x)=e^{-ip\hat{x}/\omega}\hat{U}_p(\hat{x}) \\
V_q(x)=e^{iq\hat{x}/\omega}\hat{V}_q(\hat{x}) \;,
\end{split}
\ee
where
\be
\frac{p\hat{x}}{\omega}=\sum_{a=\LCp,\LCm,\LCperp}\frac{p_a\hat{x}^a}{\omega_a} \;.
\ee
The Dirac equation~\eqref{Dirac_phi_varphi_2} becomes
\be\label{Dirac_phi_varphi_scaled}
\begin{split}
i\hat{D}_\LCp\hat{\phi}&=\frac{1}{2}(1-\sigma_\LCperp\hat{D}_\LCperp)\hat{\varphi} \\
i\hat{D}_\LCm\hat{\varphi}&=\frac{1}{2}(1+\sigma_\LCperp\hat{D}_\LCperp)\hat{\phi} \;,
\end{split}
\ee
where
\be
\begin{split}
U:&\qquad\hat{D}_\mu =\omega_\mu\hat{\partial}_\mu-ip_\mu+iA_\mu \\
V:&\qquad\hat{D}_\mu =\omega_\mu\hat{\partial}_\mu+iq_\mu+iA_\mu \;.
\end{split}
\ee

We have removed all large factors from the Dirac equation~\eqref{Dirac_phi_varphi_scaled}. However, it is perhaps not obvious that the small factors multiplying the derivative terms could not still lead to problems. Given the above discussion about how the frequencies scale under the boost, we will assume that $\omega_\LCp$ is not so small as to cause any numerical problems. The transverse-derivative terms, $\omega_\LCperp\partial_\LCperp$, will simply become less and less relevant as $\omega_\LCperp$ decreases, and in the limit $\omega_\LCperp\to0$ they simply become negligible. The background field and the wave functions still depend on $\hat{x}^\LCperp$ in this limit, but only as parameters; i.e. when solving the Dirac equation on a grid in $\hat{x}^\LCperp$, each grid point can be treated separately, since the $\partial_\LCperp$ terms, which otherwise couple different grid points, drop out in this limit. For $\omega_\LCm\hat{\partial}_\LCm$, on the other hand, we have to be more careful to avoid numerical problems for $\omega_\LCm\ll1$. Dealing with this problem is especially important given that $\omega_\LCm$ is likely to be much smaller than $\omega_\LCp$, as argued around in~\eqref{frequency_hierarchy}.

\begin{figure}
    \centering
    \includegraphics[width=\linewidth]{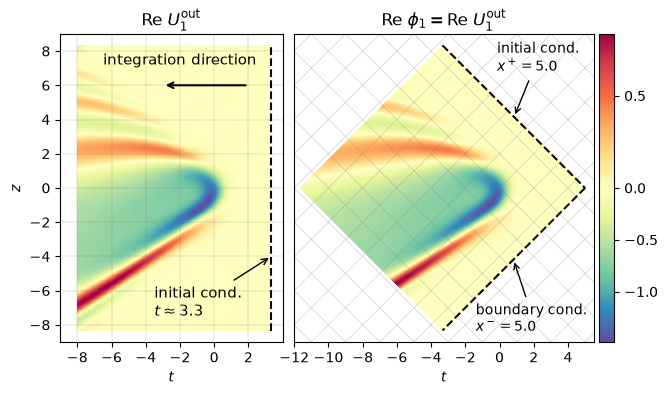}
    \caption{Scattered electron wave function $\hat{U}_{\rm out}^{\rm scat}(t,z)$ obtained with the instant form (first plot) or the light-front form (second plot). The background wave function is $U_{\rm out}^{\rm back}=u_p e^{-ipx}$ with $p^3=0.35$ and $p^\LCperp=0$, and the background field is $A_0(t,z)=e^{-(\omega t)^2-(\omega z)^2}$ with $\omega=1/3$.}
    \label{fig:t_vs_LF_integration}
\end{figure}

\begin{figure}
    \centering
    \includegraphics[width=.8\linewidth]{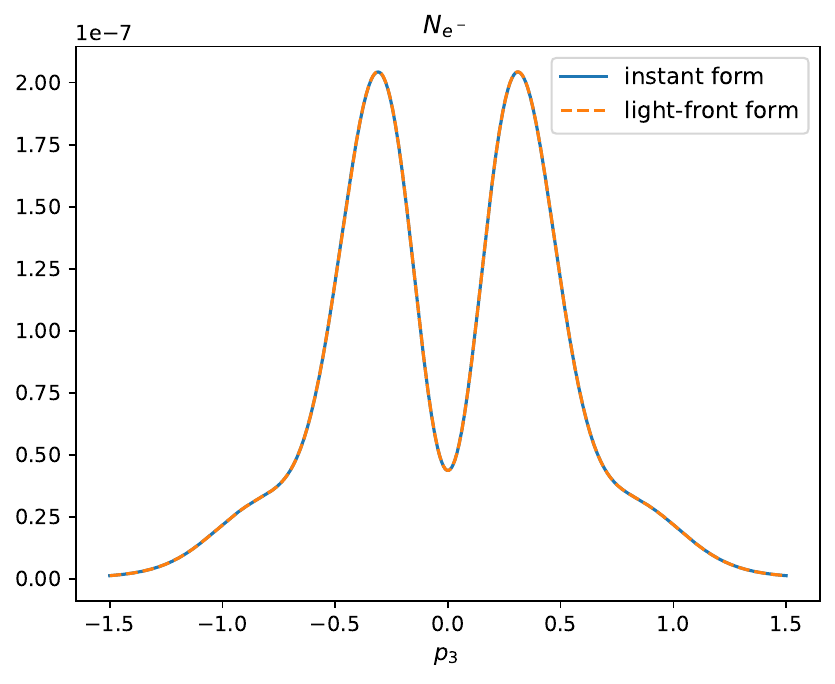}
    \includegraphics[width=.8\linewidth]{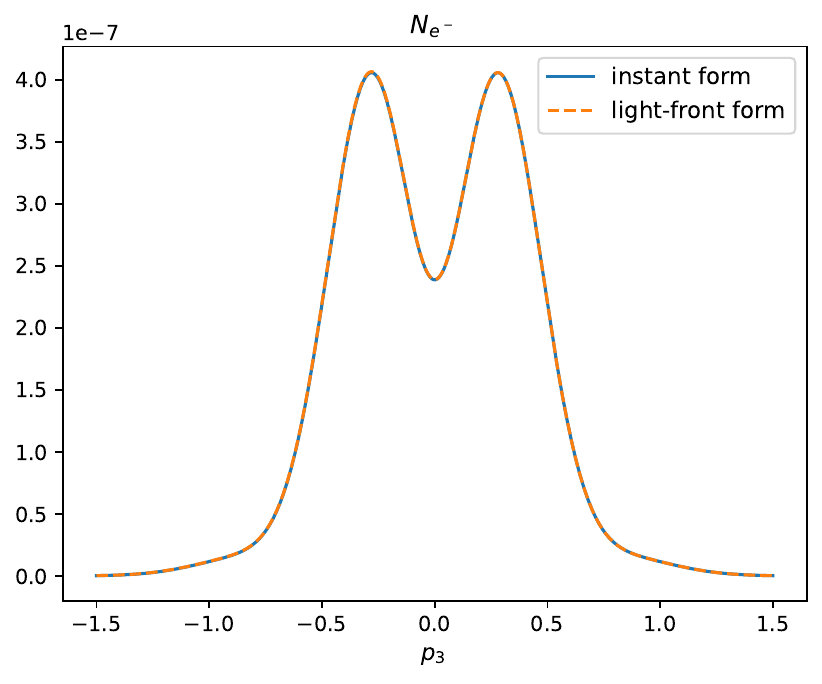}
    \caption{Electron momentum spectrum for $A_0(t,z)=e^{-(\omega t)^2-(\omega z)^2}$ in the first plot and $A_0(t,z)=e^{-(\omega t)^2-(\omega z)^2-(\omega x)^2}$ in the second plot, with $\omega=1/3$. The instant-form results have been obtained by integrating the Dirac equation with initial conditions on the surface $(\hat{t}\approx+3.3,-8\lesssim \hat{z}\lesssim8)$ (with $\hat{t}=\omega t$ etc.) and integrating backwards in time as illustrated in Fig.~\ref{fig:t_vs_LF_integration}, and then the inner products are evaluated on the surface $(\hat{t}\approx-3.3,-8\lesssim \hat{z}\lesssim8)$.
    The light-front-form results have been obtained by integrating the Dirac equation with initial conditions on the surface $(\hat{x}^\LCp=+5, -5\lesssim\hat{x}^\LCm\leq 5)$ and then integrating backwards in lightfront time, using at each time step the boundary conditions on the surface $(-5\lesssim\hat{x}^\LCp\leq 5, \hat{x}^\LCm=+5)$. The inner products are evaluated on the surface formed by the combination of $(\hat{x}^\LCp\sim-5, -5\lesssim\hat{x}^\LCm\leq 5)$ and $(-5\lesssim\hat{x}^\LCp\leq 5, \hat{x}^\LCm\sim-5)$ (i.e. the two edges of the integration domain in the second plot in Fig.~\ref{fig:t_vs_LF_integration} that do not have dashed lines).}
    \label{fig:IF_vs_LF_Ne}
\end{figure}

\subsection{Solving the Dirac equation}

We can solve~\eqref{Dirac_phi_varphi_scaled} with the SWF approach as follows. We assume that we are looking for $U_{\rm out}$ or $V_{\rm out}$, but the same ideas can be applied to $U_{\rm in}$ or $V_{\rm in}$ with $t\to-t$. As illustrated in Fig.~\ref{fig:t_vs_LF_integration}, the conditions~\eqref{outStates} at a constant time, $t=t_{\rm max}\gg1$, turns into conditions on both a constant $x^\LCp$ surface and a constant $x^\LCm$ surface,
\be
\hat{x}^\LCp=\hat{x}^\LCp_{\rm max} \quad\text{or}\quad \hat{x}^\LCm=\hat{x}^\LCm_{\rm max}: \qquad
\phi_{\rm scat}=\varphi_{\rm scat}=0 \;,
\ee
where $\hat{x}^\LCp_{\rm max}$ and $\hat{x}^\LCm_{\rm max}$ are chosen large enough so that $F_{\mu\nu}\approx0$ for $\hat{x}^\LCp>\hat{x}^\LCp_{\rm max}$ or $\hat{x}^\LCm>\hat{x}^\LCm_{\rm max}$. 
We treat light-front time $\hat{x}^\LCp$ as the ``time'' variable and
\be
\hat{\phi}_{\rm scat}(\hat{x}^\LCp_{\rm max},\hat{x}^\LCm,\hat{x}^\LCperp)=0
\ee
as the ``initial'' condition, and then we integrate the Dirac equation backwards in $\hat{x}^\LCp$. 
Given $\hat{\phi}_{\rm scat}(\hat{x}^\LCp,\hat{x}^\LCm,\hat{x}^\LCperp)$ at a time step $\hat{x}^\LCp$ and on a grid in $(\hat{x}^\LCm,\hat{x}^\LCperp)$, we first integrate the constraint equation
\be\label{numerical_constraint_eq}
\omega_\LCm\hat{\partial}_\LCm\hat{\varphi}_{\rm scat}=a_\LCm\hat{\varphi}_{\rm scat}+b_\LCm \;,
\ee
where
\be
U:\quad a_\LCm=i(p-A)_\LCm
\qquad
V:\quad
a_\LCm=-i(q+A)_\LCm
\ee
and
\be
\begin{split}
b_\LCm=-i\bigg[&\frac{1}{2}(1+\sigma_\LCperp\hat{D}_\LCperp)\hat{\phi}_{\rm scat}\\
&+\frac{i}{2}A_\LCperp\sigma_\LCperp\hat{\phi}_{\rm back}+A_\LCm\hat{\varphi}_{\rm back}\bigg] \;,    
\end{split}
\ee
% \be\label{numerical_constraint_eq}
% \begin{split}
% i\partial_\LCm\varphi_{\rm scat}-A_\LCm\varphi_{\rm scat}&=\frac{1}{2}(1+\sigma_\LCperp D_\LCperp)\phi_{\rm scat} \\
% &+\frac{i}{2}A_\LCperp\sigma_\LCperp\phi_{\rm back}+A_\LCm\varphi_{\rm back}
% \end{split}
% \ee
with boundary condition at the upper limit $\hat{x}^\LCm=\hat{x}^\LCm_1$,
\be
\varphi_{\rm scat}(\hat{x}^\LCp,\hat{x}^\LCm_{\rm max},\hat{x}^\LCperp) = 0 \;,
\ee
to obtain $\hat{\varphi}(\hat{x}^\LCp,\hat{x}^\LCm,\hat{x}^\LCperp)$ on the $(\hat{x}^\LCm,\hat{x}^\LCperp)$ grid. Then we insert the solution into
\be\label{numerical_evol_eq}
\omega_\LCp\hat{\partial}_\LCp\hat{\phi}_{\rm scat}=a_\LCp\hat{\phi}_{\rm scat}+b_\LCp \;,
\ee
where
\be
U:\quad a_\LCp=i(p-A)_\LCp
\qquad
V:\quad
a_\LCp=-i(q+A)_\LCp
\ee
and
\be
\begin{split}
b_\LCp=-i\bigg[&\frac{1}{2}(1-\sigma_\LCperp\hat{D}_\LCperp)\hat{\varphi}_{\rm scat} \\
&-\frac{i}{2}A_\LCperp\sigma_\LCperp\hat{\varphi}_{\rm back}+A_\LCp\hat{\phi}_{\rm back}\bigg] \;,
\end{split}
\ee
% \be\label{numerical_evol_eq}
% \begin{split}
% i\partial_\LCp\phi_{\rm scat}&=A_\LCp\phi_{\rm scat}+\frac{1}{2}(1-\sigma_\LCperp D_\LCperp)\varphi_{\rm scat} \\
% &-\frac{i}{2}A_\LCperp\sigma_\LCperp\varphi_{\rm back}+A_\LCp\phi_{\rm back} \\
% \end{split}
% \ee
to obtain $\hat{\partial}_\LCp\hat{\phi}_{\rm scat}(\hat{x}^\LCp,\hat{x}^\LCm,\hat{x}^\LCperp)$. Having obtained both $\hat{\phi}$ and $\hat{\partial}_\LCp\hat{\phi}$ at $\hat{x}^\LCp$, we can evolve the wavefunction from $\hat{x}^\LCp$ to $\hat{x}^\LCp-\Delta \hat{x}^\LCp$. We repeat until $\hat{x}^\LCp=\hat{x}^\LCp_{\rm min}$, where $-\hat{x}^\LCp_{\rm min}$ is chosen large enough so that $F_{\mu\nu}\approx0$ for $\hat{x}^\LCp<\hat{x}^\LCp_{\rm min}$.  
Note that the values of $\hat{x}^\LCpm_{\rm max}$ and $\hat{x}^\LCpm_{\rm min}$ and the $(\hat{x}^\LCm,\hat{x}^\LCperp)$ grid do not change when we change the values of $\omega_\LCpm$.

% \be\label{Dirac_phi_varphi_scat}
% \begin{split}
% iD_\LCp\phi_{\rm scat}&=\frac{1}{2}(1-\sigma_\LCperp D_\LCperp)\varphi_{\rm scat} \\
% &-\frac{i}{2}A_\LCperp\sigma_\LCperp\varphi_{\rm back}+A_\LCp\phi_{\rm back} \\
% iD_\LCm\varphi_{\rm scat}&=\frac{1}{2}(1+\sigma_\LCperp D_\LCperp)\phi_{\rm scat} \\
% &+\frac{i}{2}A_\LCperp\sigma_\LCperp\phi_{\rm back}+A_\LCm\varphi_{\rm back} \;.
% \end{split}
% \ee

To use this approach for Schwinger pair production, we need $\phi_{\rm scat}(\hat{x}^\LCp_{\rm min})$ for the part of the inner products on a constant $x^\LCp$ surface~\eqref{inner_on_plus}, but we also need $\varphi_{\rm scat}(\hat{x}^\LCm_{\rm min})$ for the second part on a constant $x^\LCm$ surface~\eqref{inner_on_plus}. In other words, when using $x^\LCp$ as time, the final state $\psi_{\rm scat}(x^\LCp_{\rm min})$ is not enough to obtain the pair-production probability, in agreement with~\cite{Tomaras:2001vs}. Instead, during the evolution from $\hat{x}^\LCp_{\rm max}$ to $\hat{x}^\LCp_{\rm min}$, we store $\hat{\varphi}_{\rm scat}(\hat{x}^\LCp,\hat{x}^\LCm_{\rm min},\hat{x}^\LCperp)$ at each time step $\hat{x}^\LCp$.

\subsection{Parallelization}

At least before assuming that the frequencies in the $x^\LCp$ and $x^\LCm$ directions are of different orders of magnitude, the equations~\eqref{numerical_constraint_eq} and~\eqref{numerical_evol_eq} have a symmetry under $x^\LCp\leftrightarrow x^\LCm$. We call~\eqref{numerical_constraint_eq} a constraint equation, but mathematically it has the same form as the ``time''-evolution equation~\eqref{numerical_evol_eq}. We could therefore also solve~\eqref{numerical_constraint_eq} with methods that treat the boundary condition at $\hat{x}^\LCm=\hat{x}^\LCm_{\rm max}$ as an initial condition and then integrate backwards with $\hat{x}^\LCm$ as a second time parameter. While this is possible, common solvers, such as different types of Runge-Kutta methods, are sequential; i.e. to obtain the solution $y_{n+1}$ at step $t_{n+1}$, one first has to find the solution at the previous steps $(y_{n},y_{n-1},\dots)$. But having a sequential integration in $\hat{x}^\LCm$ nested inside an outer sequential integration in $\hat{x}^\LCp$ may prevent one from fully utilizing the parallelization that is possible on a GPU. We can instead solve the inner $\hat{x}^\LCm$ integration with the following parallel-in-time approach.

For notational simplicity, and because the ideas are general, we use the temporary notation $\hat{x}^\LCm\to x$ and $\hat{\varphi}_{\rm scat}\to f(x)$. We are interested in solving linear ODEs of the form
\be\label{df_af_b}
f'(x)=a(x)f(x)+b(x)
\qquad
f(+\infty)=0 \;.
\ee
We consider a fixed grid, $x=x_n$ $n=0,\dots,N-1$, with uniform spacing, $x_{n+1}-x_n=h=\text{const.}$, and $x_0=x_{\rm min}$ and $x_{N-1}=x_{\rm max}$ chosen so that $b(x)\approx0$ for $x<x_{\rm min}$ and $x>x_{\rm max}$. The solution at $x_n$ can be approximately obtained from the solution at some ``previous'' points as an affine recursive map
\be\label{affine_map}
F_n = A_n F_{n+1} + B_n \;,
\ee
where
\be
F_n=(f_n,f_{n+1},\dots f_{n+M-1}) 
\ee
and the length of the stencil $M\lesssim\mathcal{O}(5)$ depends on the type and order of the chosen integration method.

The composition of two steps as in~\eqref{affine_map} gives
\be
F_n=A_n A_{n+1}F_{n+2}+A_n B_{n+1}+B_n \;,
\ee
which can be expressed in terms of an associative binary operator $\otimes$ as
\be
(A,B)\otimes(A',B') = (AA',AB'+B) \;.
\ee
Repeated use of this composition gives
\be
F_n = \tilde{A}_n F_{N'} + \tilde{B}_n \;,
\ee
where
\be
\begin{split}
(\tilde{A}_n,\tilde{B}_n)&=(A_n,B_n)\otimes(A_{n+1},B_{n+1})\\
&\otimes\dots\otimes(A_{N'-1},B_{N'-1}) 
\end{split}
\ee
and $N'=N-M$. The $M$ grid points closest to $x_{\rm max}$ are treated differently, but in our case we simply have $f(x)\approx0$ at $x_{N-m},\dots,x_N$  
This is called a prefix sum, and the construction of the compositions for all grid points $n=0,\dots,N-1$ can be done in parallel~\cite{Blelloch1990,Parallel_in_Time_Newton}. We have used the implementation \texttt{jax.lax.associative\_scan} in JAX~\cite{jax2018github}.
Thus, with this parallel-in-time prefix sum, we can avoid sequential integration of the constraint equation, which makes this much faster than more standard integration methods.

While our motivation here is to apply these ideas to nonlinear Breit-Wheeler pair production, the method just described for finding the wave functions can also be used for Schwinger pair production. As first check of these new methods, we confirm that this light-front approach produces the same results as our previous instant-form approach for Schwinger pair production in Fig.~\ref{fig:IF_vs_LF_Ne}.

\subsection{Stability for $\omega_\LCm\ll1$}

We have dealt with the parallelization problem, but we still need to find a way to avoid numerical instability when applying this to~\eqref{numerical_constraint_eq} for $\omega_\LCm\ll1$. Many different integration methods can be put in the form~\eqref{affine_map}. We need to find one that does not become unstable for $\omega_\LCm\ll1$.

Let $x_o$ be one of the grid points and assume that we have already found the solution at $x_n$ with $n>o$. Near $x_o$ we can expand the solution into a power series,
\be
x\approx x_o:\quad
f(x)\approx P(x)=\sum_{n=0}^M \left(\frac{x-x_o}{h}\right)^n c_n \;,
\ee
and we can determine the coefficients $c_n$ by demanding that
\be
\begin{split}
P(x_{o+s})&=f(x_{o+s})=f_{o+s} \qquad s=1,\dots,M \\
P'(x_o)&=f'(x_o)=a_o f_o+b_o \;,
\end{split}
\ee
which can be expressed in terms of the Vandermonde matrix $V_{sn}=s^n$ as
\be
V_{sn}c_n=f_{o+s}
\qquad
c_1=h(a_o f_o+b_o) \;.
\ee
If, for example, $M=3$, then this can be expressed as
\be
\begin{pmatrix}
 1 & 1 & 1 & 1 \\
 1 & 2 & 4 & 8 \\
 1 & 3 & 9 & 27 \\
 0 & 1 & 0 & 0 \\
\end{pmatrix}
\begin{pmatrix}
    c_0\\c_1\\c_2\\c_3
\end{pmatrix}
=
\begin{pmatrix}
    f_{o+1}\\ f_{o+2}\\ f_{o+3}\\ h(a_o f_o+b_o)
\end{pmatrix} \;.
\ee
Solving for $f_o=c_0$ gives
\be\label{f_o_implicit}
f_o=\frac{1}{11+6ha_o}(-6hb_o+18f_{o+1}-9f_{o+2}+2f_{o+3}) \;.
\ee
This can be expressed as~\eqref{affine_map} with $M=3$.

\begin{figure}
    \centering
    \includegraphics[width=0.9\linewidth]{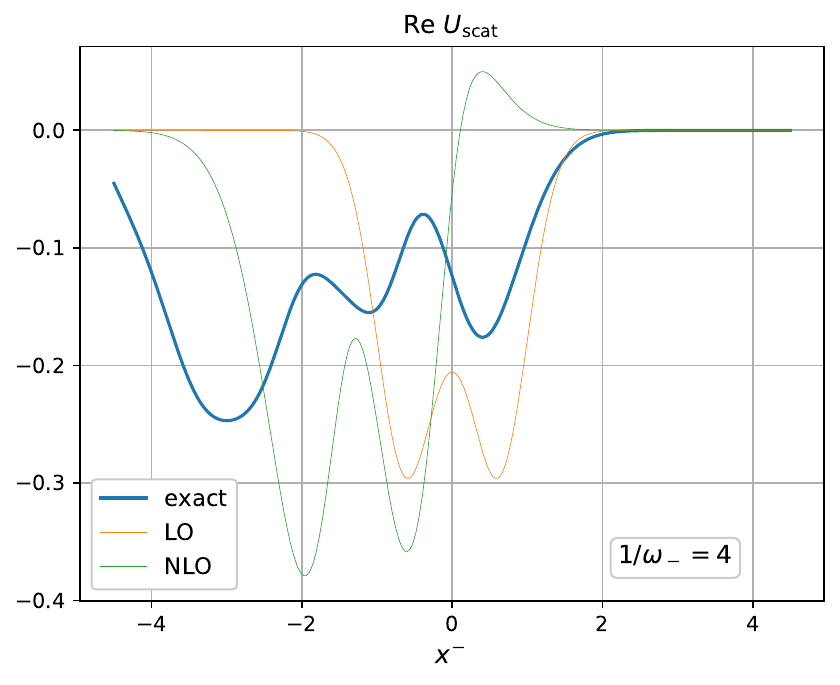}
    \includegraphics[width=0.9\linewidth]{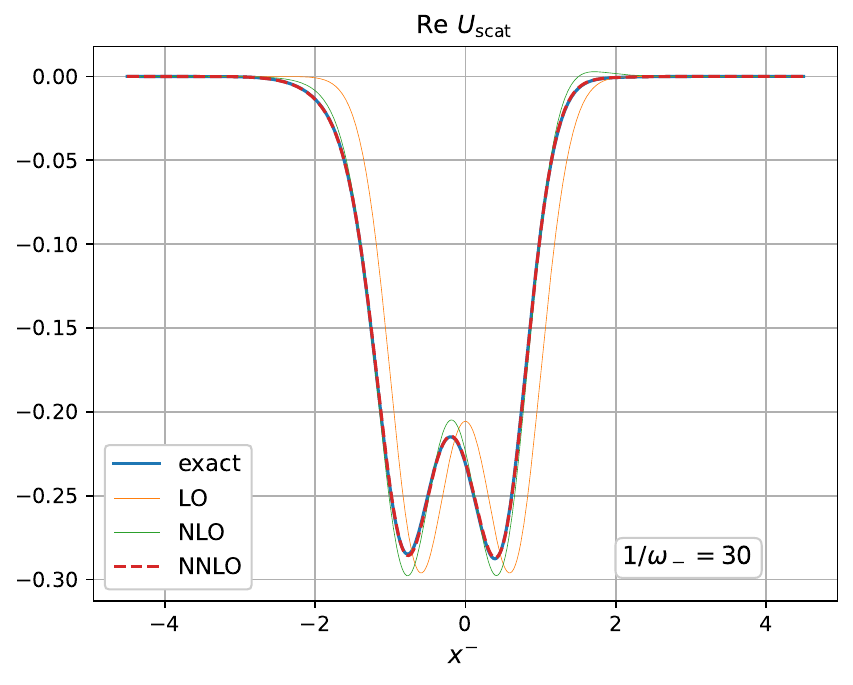}
    \includegraphics[width=0.9\linewidth]{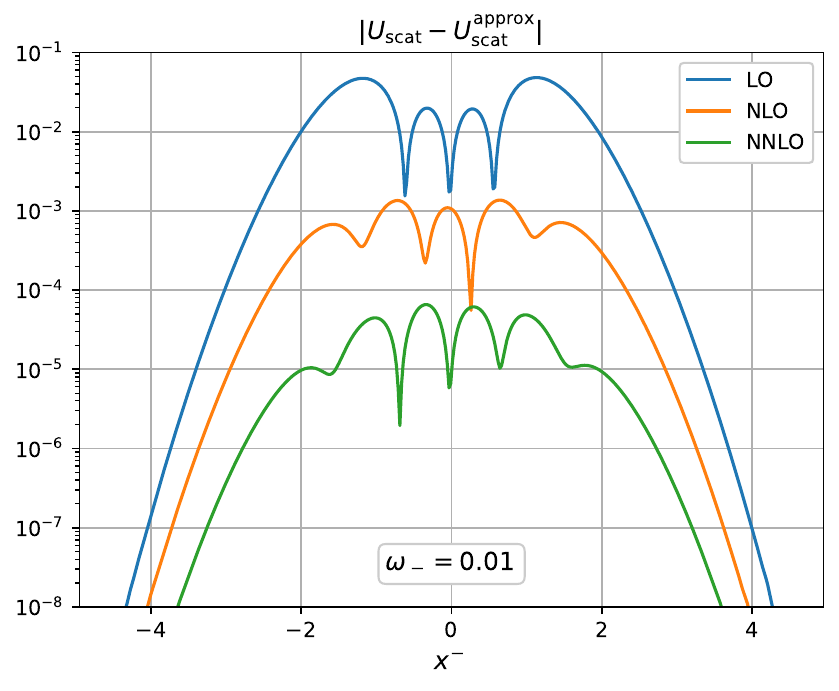}
    \caption{The first spinor component of $\hat{U}_{\rm scat}^{\rm out}$ with $(p^1,p^2,p^3)=(-0.5,0,0.6)$ and $u_\phi\propto(1,0)$, for $A_1=\exp(-[\omega_\LCp x^\LCp]^2-[\omega_\LCm x^\LCm]^2)$ with $\omega_\LCp=1/4$. LO includes only the first term in the $\omega_\LCm\ll1$ expansion in~\eqref{ode_omega_expansion}, NLO includes the first two terms, and NNLO includes the first three terms. Since this example does not depend on $x^\LCperp$, LO agrees with the Volkov solution~\eqref{Volkov_pre}.}
    \label{fig:NNLO_omega}
\end{figure}

When applying this to~\eqref{numerical_constraint_eq} we have $a=a_\LCm/\omega_\LCm$ and $b=b_\LCm/\omega_\LCm$. If we keep the grid distance $h$ fixed and take $a\gg1$ and $b\gg1$, then~\eqref{f_o_implicit} gives $f_o\approx-b_o/a$, which is the solution to the algebraic equation obtained by dropping the derivative term in~\eqref{df_af_b}. Also, as $\text{Re }a_\LCm=0$, the denominator in~\eqref{f_o_implicit} does not vanish anywhere. This suggests that we can use~\eqref{f_o_implicit} for arbitrary small values of $\omega_\LCm$ without having to change the grid.

To check that this is indeed the case, we compare the results obtained with~\eqref{f_o_implicit} with the results obtained with a $\omega_\LCm\ll1$ expansion of~\eqref{df_af_b},
\be\label{ode_omega_expansion}
f(x)=-\left(\frac{1}{a}+\frac{1}{a}\partial_x\frac{1}{a}+\frac{1}{a}\partial_x\frac{1}{a}\partial_x\frac{1}{a}+\dots\right)b \;.
\ee
Consider the first plot in Fig.~\ref{fig:NNLO_omega} for $\omega_\LCm=1/4$.
It shows that, for moderately small values of $\omega_\LCm$, this expansion fails to predict the correct qualitative behavior of the wave function $U_{\rm scat}$, because the expansion goes to zero at $\hat{x}^\LCm_{\rm min}$ as a consequence of $b_\LCm\to0$ as $\hat{x}^\LCm\to \hat{x}^\LCm_{\rm min}$, while the actual $U_{\rm scat}$ remains nonzero beyond $\hat{x}^\LCm<\hat{x}^\LCm_{\rm min}$. 
As we decrease $\omega_\LCm$ we find that $U_{\rm scat}$ starts to become small at $\hat{x}^\LCm_{\rm min}$. For the example in Fig.~\ref{fig:NNLO_omega} with $\omega_\LCm=1/30$, we find a good convergence to the exact result by summing the first three terms in~\eqref{ode_omega_expansion}. It is then not surprising that the expansion will be even closer to the exact result when we decrease $\omega_\LCm$ to $1/100$ as in the last plot in Fig.~\ref{fig:NNLO_omega}. However, the conclusion is not just that the expansion~\eqref{ode_omega_expansion} converges to the exact result, but that the integration rule~\eqref{f_o_implicit} continues to work for very small values of $\omega_\LCm$, without the need to change the value of $h$. For $\omega_\LCm=10^{-4}$, we find $|U_{\rm scat}-U_{\rm scat}^{\rm approx.}|$ is $\sim\mathcal{O}(10^{-3})$ for LO and $\sim\mathcal{O}(10^{-7})$ for NLO and with a constant grid spacing of $h=\hat{x}^\LCm_{n+1}-\hat{x}^\LCm_n\sim0.02$. We have expressed these errors as $\sim\mathcal{O}$ rather than $=\mathcal{O}$ since the precise errors might depend on the choice of $h$, the length of the integration stencil $M$, and the error due to integration from $\hat{x}^\LCp_{\rm max}$ to $\hat{x}^\LCp_{\rm min}$. However, the main point here is that integration rule~\eqref{f_o_implicit} does indeed seem to be generally stable.               

\subsection{Leading order in $\omega_\LCm\ll1$ and $\omega_\LCperp\ll1$}

In the limit $\omega_\LCm\to0$, the constraint equation~\eqref{numerical_constraint_eq} is solved by the leading order in~\eqref{ode_omega_expansion}. If we also take the limit $\omega_\LCperp\to0$ then the evolution equation~\eqref{numerical_evol_eq} reduces to
\be
\omega_\LCp\hat{\partial}_\LCp\hat{U}_\phi^{\rm LO}=i\bigg((p-A)_\LCp-\frac{1+(p-A)_\LCperp^2}{4(p-A)_\LCm}\bigg)\hat{U}_\phi^{\rm LO}
\ee
and similarly for $\hat{V}_\phi$. This equation is straightforward to integrate. As argued around~\eqref{gauge_tilde_prime}, it is natural to have $A_\LCpm\to0$ in this limit, which gives
\be\label{Volkov_exp}
\begin{split}
&\hat{U}_\phi^{\rm LO}=u_\phi e^{-iS} \\
&S(\hat{x}^\LCp,\hat{x}^\LCm,\hat{x}^\LCperp)=\int^{\hat{x}^\LCp}\frac{A_\LCperp^2-2A_\LCperp p_\LCperp}{4\omega_\LCp p_\LCm} \;.
\end{split}
\ee

From the constraint equation we have
\be
\hat{U}_\varphi^{\rm LO}=\frac{1}{2p_\LCm}\left(1-i[p-A]_\LCperp\sigma_\LCperp\right)\hat{U}_\phi^{\rm LO} \;.
\ee
Combining the two 2D spinors $\hat{U}_\phi^{\rm LO}$ and $\hat{U}_\varphi^{\rm LO}$ into a 4D spinor gives
\be\label{Volkov_pre}
\begin{split}
\hat{U}_{\rm LO}&=(\hat{U}_{\rm LO})_\LCp+(\hat{U}_{\rm LO})_\LCm
=\frac{1}{4p_\LCm}(1+\slashed{\pi})\gamma^\LCp u e^{-iS} \\
&=\bigg(1+\frac{\gamma^\LCp}{4p_\LCm}\slashed{a}\bigg)u e^{-iS} \;,
\end{split}
\ee
where $\pi_\mu$ is given by
\be
\pi_\LCperp = p_\LCperp -A_\LCperp
\qquad
\pi_\LCm=p_\LCm
\qquad
\pi_\LCp=\frac{1+\pi_\LCperp^2}{4p_\LCm} \;.
\ee
We recognize~\eqref{Volkov_exp} and~\eqref{Volkov_pre} as the standard representation of the Volkov solution, but with the gauge potential depending on $\hat{x}^\LCm,\hat{x}^\LCperp$ in a parametric way rather than being purely a function of $x^\LCp$. This is what one should expect from previous studies~\cite{Akhiezer:1993cj,DiPiazza:2013vra,DiPiazza:2016maj}.

\begin{figure}
    \centering
    \includegraphics[width=\linewidth]{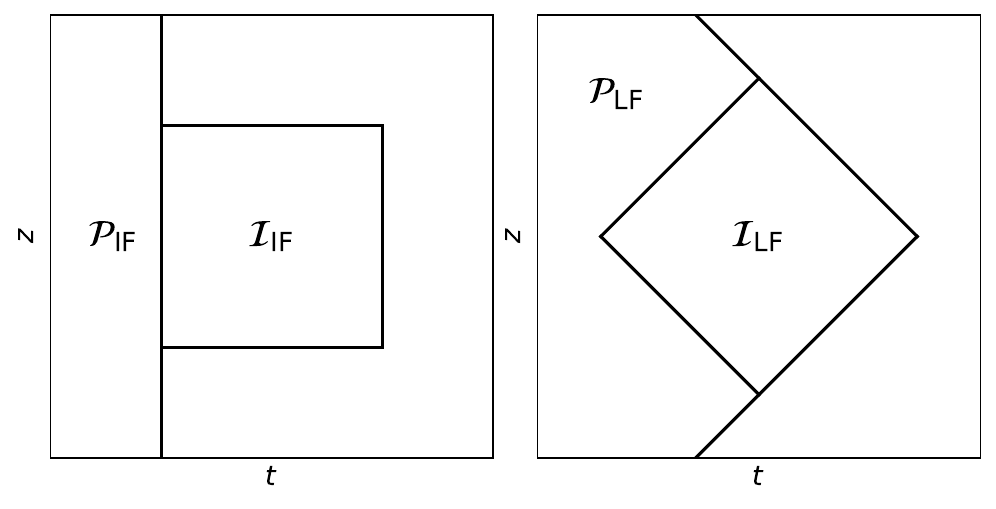}\\
    \includegraphics[width=\linewidth]{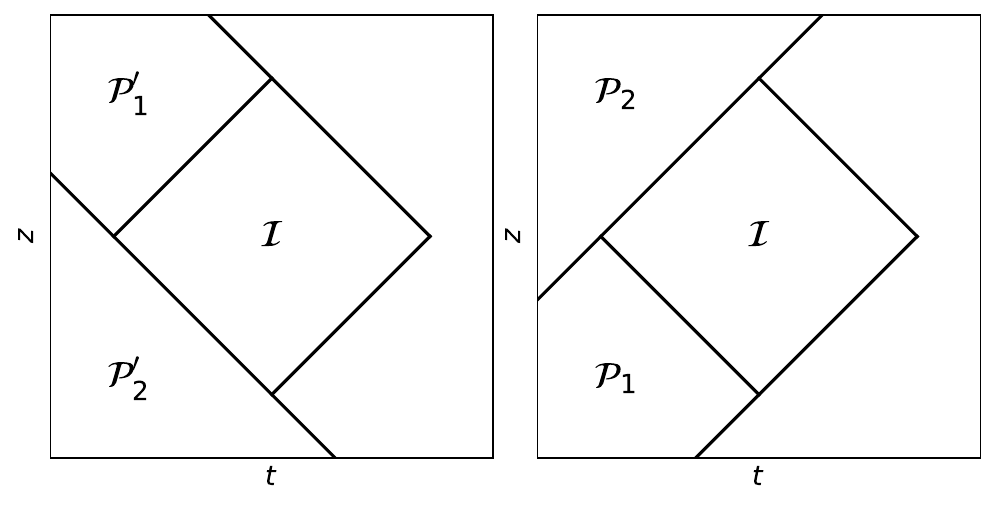}
    \caption{Regions for spacetime integrals for the amplitude of nonlinear Breit-Wheeler pair production.}
    \label{fig:regions_plot}
\end{figure}

\subsection{Numerical approach for BW}

So far, we have explained how to calculate inner products and how to solve the Dirac equation when using the light-front form. This is all we need for Schwinger pair production, but for BW we need to derive some additional formulas.
As in~\cite{Torgrimsson:2025ihd} we first separate the BW amplitude~\eqref{M_BW} as
\be\label{M_BW_sep}
M=\sum_{a,b}M_{a,b}=\sum_{a,b}\int\ud^4x\,\bar{U}_a\slashed{\epsilon}e^{-ilx}V_b \;,
\ee
where the sum is over $U_a=U^{\rm out}_{\rm back}, U^{\rm out}_{\rm scat}$ and $V_b=V^{\rm out}_{\rm back}, V^{\rm out}_{\rm scat}$. $M_{\rm back, back}=0$ since $\delta^4(p+q-l)=0$. 

By factoring out the rapidly varying phases as in~\eqref{psi_hat_LF}, we find that each term in~\eqref{M_BW_sep} share the same the exponential part,
\be\label{pqlx}
\begin{split}
(p+q-l)x&=\sum_{a=1,2,-}\frac{(p_a+q_a-l_a)}{\omega_a}\hat{x}^a \\
&+\left(\frac{1+p_\LCperp^2}{4p_\LCm}+\frac{1+q_\LCperp^2}{4q_\LCm}-\frac{l_\LCperp^2}{4l_\LCm}\right)\frac{\hat{x}^\LCp}{\omega_\LCp} \;.
\end{split}
\ee
We see from the terms in the first row that the dominant contribution comes from
\be\label{Delta_a_new}
p_a+q_a-l_a=\mathcal{O}(\omega_a) 
\qquad
a=\perp,- \;.
\ee
Thus, the momentum spectrum will be sharply peaked at $p_a+q_a=l_a$ for $\omega_a\ll1$. If we had started with a plane-wave background, which only depends on lightfront time $f(\omega_\LCp x^\LCp)$, then we would have found a delta function $\delta^3(p_a+q_a-l_a)$. The second row of~\eqref{pqlx} does not necessarily require any additional rescaling, because the boost makes $\omega_\LCp$ larger, and in the frequency hierarchy~\eqref{frequency_hierarchy_tilde} we can assume that $\omega_\LCp$ is not very small. When integrating over the momenta of the final-state particles, \eqref{Delta_a_new} tells us where the spectrum has a peak and how wide the peak is, which helps us to find a suitable grid. However, such an integration can be done at the end of the computation, and each of the momentum grid points can be treated separately, so we turn now our focus to the spacetime integrals. 

In the instant form, we dealt with these space-time integrals as follows.
The three nonzero terms in~\eqref{M_BW_sep} contain $U_{\rm scat}$ and/or $V_{\rm scat}$, so for any finite $t$, the ${\bf x}$ integrand has finite support. However, after integrating over ${\bf x}$, we find a $t$ integrand that does not vanish in the past light cone, i.e. for $t<t_{\rm in}$.  
In~\cite{Torgrimsson:2025ihd} we dealt with this in two different ways: One involves a partial integration in $t$, while the other involves splitting the time integral into two pieces, 
\be\label{past_finite}
\int_{-\infty}^\infty\ud t = \int_{-\infty}^{t_{\rm min}}\ud t + \int_{t_{\rm min}}^{t_{\rm max}} \;.
\ee
There is no term for $t>t_{\rm max}$ because $\psi_{\rm out}^{\rm scat}(t>t_{\rm max})=0$. The spacetime regions for the two terms in~\eqref{past_finite} are illustrated by $\mathcal{P}_{\rm IF}$ and $\mathcal{I}_{\rm IF}$ in Fig.~\ref{fig:regions_plot}. With $t$ and $z$ as coordinates, we have for convenience chosen $\mathcal{I}_{\rm IF}$ as a rectangle, but its defining feature is that it should be a finite region that covers the region where the background field is nonzero. The integral over the infinite region $\mathcal{P}_{\rm IF}$ can be calculated analytically after computing the Fourier transform of $U_{\rm scat}(t_{\rm min},{\bf x})$ and $V_{\rm scat}(t_{\rm min},{\bf x})$ on the border between $\mathcal{P}_{\rm IF}$ and $\mathcal{I}_{\rm IF}$. 

A first guess for how to generalize the above approach to the light-front form might be to split the $x^\LCp$ integral as
\be\label{past_finite_LF_0}
\int_{-\infty}^\infty\ud x^\LCp = \int_{-\infty}^{x^\LCp_{\rm min}}\ud x^\LCp + \int_{x^\LCp_{\rm min}}^{x^\LCp_{\rm max}} \;.
\ee
The first term corresponds to $\mathcal{P}'_2$ in Fig.~\ref{fig:regions_plot}. The problem is that there is in this case a third term, coming from the integral over the $\mathcal{P}'_1$ region. The reason for this extra term is that, while the $z$ integrand has finite support on constant-$t$ surfaces, the $x^\LCm$ integrand is not finitely supported on constant-$x^\LCp$ surfaces (except for $x^\LCp>x^\LCp_{\rm max}$ where the integrand is trivially zero). 
We have already seen that when using the light-front formalism we need conditions on two surfaces to determine the wave functions, and we need to integrate on two surfaces to obtain the inner products. 
Now for BW it seems we also need two exterior regions ($\mathcal{P}'_1$ and $\mathcal{P}'_2$), while we only needed one in the instant form ($\mathcal{P}_{\rm IF}$). However, we will show below that a convenient choice of frame allows us to consider just one exterior region.

We consider first a more general split of the spacetime integrals into interior $\mathcal{I}$ and past-exterior $\mathcal{P}$ terms, 
\be
\int\ud^4x=\int_\mathcal{I}\ud^4x + \int_\mathcal{P}\ud^4 x \;.
\ee
We choose $\mathcal{I}$ large enough so that it covers the region where the background field is nonzero, but not much larger than that. 
$\mathcal{P}$ can be chosen as the part of the past light cone that is outside of $\mathcal{I}$. One such choice would be $\mathcal{I}_{\rm LF}$ and $\mathcal{P}_{\rm LF}$ in Fig.~\ref{fig:regions_plot}. However, the important feature of $\mathcal{P}$ is that it should be large enough to cover the region where $\psi^{\rm out}_{\rm scat}\ne0$, but small enough that the incoming wave functions should be trivial plane waves in $\mathcal{P}$, i.e. 
\be
\begin{split}
    \mathcal{I}:& \qquad A_\mu\ne0 \\
    \mathcal{P}:& \qquad A_\mu\approx0 \qquad \psi^{\rm out}_{\rm scat}\ne0 \qquad \psi^{\rm in}_{\rm scat}\approx0 \;.
\end{split}
\ee
Since $\psi^{\rm in}_{\rm scat}$ vanishes in the future light cone, we could also choose $\mathcal{P}$ as $\mathcal{P}_{\rm IF}$, $\mathcal{P}'_1\cup\mathcal{P}'_2$ or $\mathcal{P}_1\cup\mathcal{P}_2$ in Fig.~\ref{fig:regions_plot}.

% \be
% \begin{array}{c|c|c}
%      & x^\LCp & x^\LCm \\ \hline
%     \mathcal{I} & (x^\LCp_{\rm min},x^\LCp_{\rm max}) & (x^\LCm_{\rm min},x^\LCm_{\rm max}) \\
%     \mathcal{P}'_1 & (x^\LCp_{\rm min},x^\LCp_{\rm max}) & (-\infty,x^\LCm_{\rm min}) \\
%     \mathcal{P}'_2 & (-\infty,x^\LCp_{\rm min}) & (-\infty,\infty) \\
%     \mathcal{P}_1 & (-\infty,x^\LCp_{\rm min}) & (x^\LCm_{\rm min},x^\LCm_{\rm max}) \\
%     \mathcal{P}_2 & (-\infty,\infty) & (-\infty,x^\LCm_{\rm min})
% \end{array} \;,
% \ee
% as illustrated in Fig.~\ref{fig:regions_plot}. 
% While
% \be
% \mathcal{P}\ne\mathcal{P}'_1+\mathcal{P}'_2\ne\mathcal{P}_1+\mathcal{P}_2 \;,
% \ee
% we still have equality signs in~\eqref{P_P1_P2} because $U_{\rm scat}$ and $V_{\rm scat}$, and hence also the integrand, vanish outside the past light cone.
% The integral $\mathcal{I}$ can be integrated as is. 

In $\mathcal{P}$, $\psi_{\rm back}$ is an exact solution to the Dirac equation, which implies that $\psi_{\rm scat}$ is also an exact solution in $\mathcal{P}$. We can therefore express $U_{\rm out}^{\rm scat}$ and $V_{\rm out}^{\rm scat}$ as superpositions of the in wave functions $U_{\rm in}$ and $V_{\rm in}$. Moreover, in $\mathcal{P}$ we have $U_{\rm in}\approx U_{\rm back}$ and $V_{\rm in}\approx V_{\rm back}$, so this becomes a superposition of plane waves, which is what allows us to perform the spacetime integral in $\mathcal{P}$ analytically. 
To make the notation more compact, we write the background waves as
\be
B_{\sigma,S}(P) = w_{\sigma,S}(P)e^{-i\sigma Px} \qquad\sigma=\pm
\ee
where
\be
w_{\LCp,S}(P) = u_S(P)
\qquad
w_{\LCm,S}(P) = v_S(P) \;.
\ee
In $\mathcal{P}$ we then have
\be\label{B_super}
\begin{split}
U_s^{\rm scat}&= \sum_{\sigma,S}\int\ud^3\tilde{P}(B_{\sigma,S}(P)|U_s^{\rm scat})w_S(P)e^{-i\sigma Px} \\
V_r^{\rm scat}&= \sum_{\varsigma,R}\int\ud^3\tilde{Q}(B_{\varsigma,R}(Q)|V_r^{\rm scat})w_R(Q)e^{-i\varsigma Qx} \;.
\end{split} 
\ee
In this notation, $(p,s)$ and $(q,r)$ are the momenta and spins of the observed final-state particles, while $(P,S)$ and $(Q,R)$ are integration/summation variables for the sum over unobserved initial states.

To compute these inner products, we are faced with another key difference between the instant and light-front forms. In the instant form, the inner products involve $z$ integrands that decay rapidly for large $|z|$, since $\psi_{\rm scat}$ vanishes outside the past light cone, which means that the $z$ integral can be performed with a simple trapezoidal rule or with FFT. In the light-front form, the split of the inner products into two terms~\eqref{inner_plus_minus} gives two integrands that do not decay to zero at the corner $(x^\LCp_{\rm min},x^\LCm_{\rm min})$ and which are not smoothly connected there. However, this is not a big problem, as we can instead use a Filon-type approach, in which we integrate between one grid point $x_i$ and the next $x_{i+1}=x_i+h$ as 
\be
\int_{x_i}^{x_{i+1}}\ud x\, f(x)e^{i\Omega x}\approx h e^{i\Omega x_i}\sum_{n=0}^{N_s-1}c_n(x_i)J_n(h\Omega) \;,
\ee
where
\be
f(x)\approx\sum_{n=0}^{N_s-1}c_n(x_i)\left(\frac{x-x_i}{h}\right)^n
\ee
and
\be
J_n(\omega)=\int_0^1\ud y\,y^n e^{i\omega y}=(-i\partial_\omega)^n\frac{i}{\omega}\left(1-e^{i\omega}\right) \;.
\ee

\begin{figure*}
    \centering
    \includegraphics[width=0.85\linewidth]{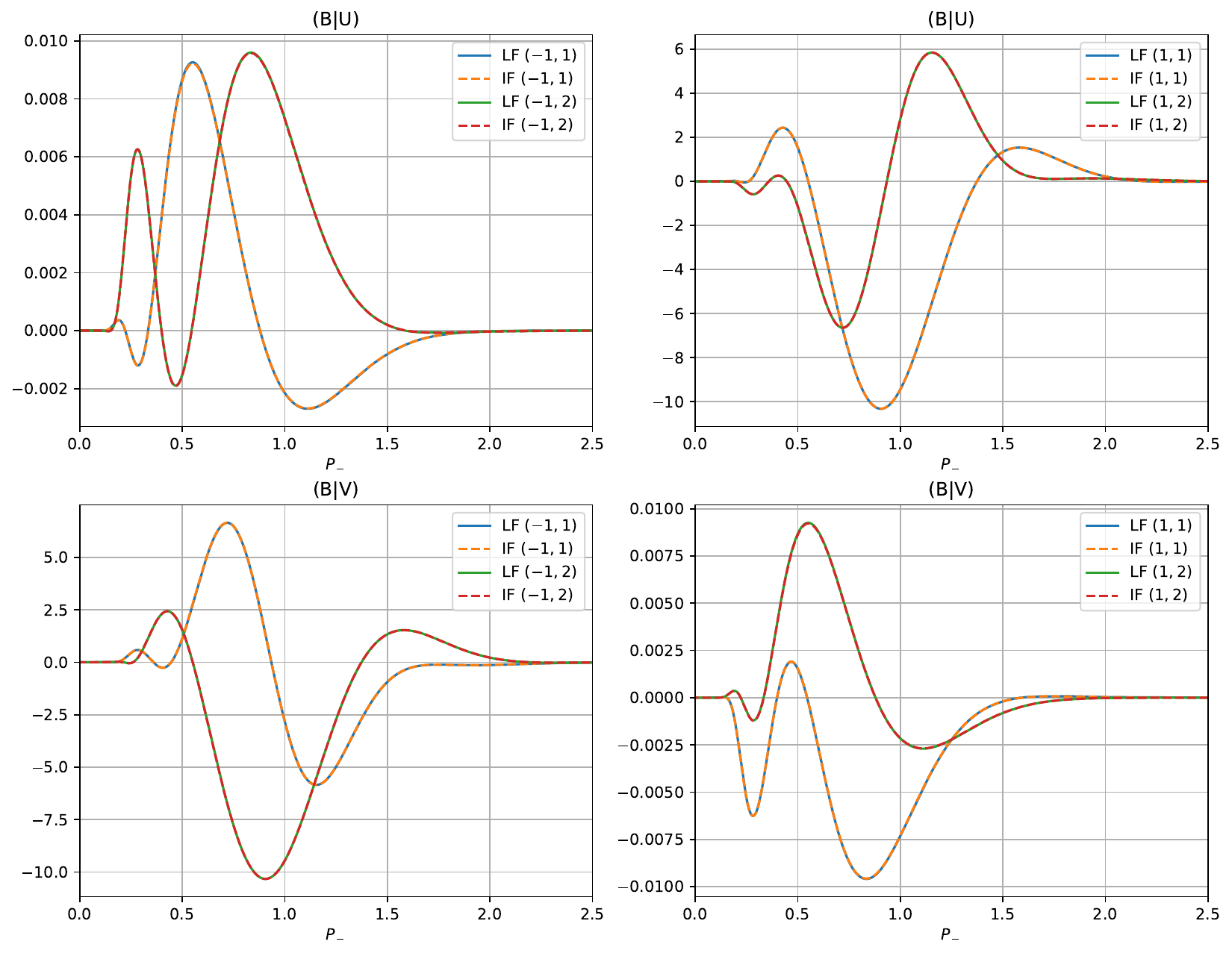}
    \caption{Inner products~\eqref{B_super} for $A_1(t,z)=\exp(-[\omega t]^2-[\omega z]^2)$ with $\omega=1/4$. The observed final-state electron momentum is $(p^1,p^2,p^3)=(-0.5,0,0.6)$ and its spin is given by $u_\phi\propto(1,0)$. The observed final-state positron momentum is $(q^1,q^2,q^3)=(0.5,0,0.6)$ and its spin is given by $v_\phi\propto(0,1)$. The $(\sigma,S)$ lines show the inner products with $B_{\sigma,S}(P_\LCm)$, with $(w_{\sigma,1})_\phi\propto(1,0)$ and $(w_{\sigma,2})_\phi\propto(0,1)$, which correspond to the spin states in~\eqref{w_rho_lambda} with $\rho=(0,\pi)$ and $\lambda=0$. The conclusion is that $|(U|V)|\ll|(U,U)|, |(V,V)|$, justifying~\eqref{UU_VV_super}.}
    \label{fig:inner_products}
\end{figure*}

In the parameter regimes we have in mind here, Schwinger pair production is exponentially suppressed compared to BW, so we can neglect inner products between particle and antiparticle states, $(U|V)\approx0$, so that~\eqref{B_super} reduces to 
\be\label{UU_VV_super}
\begin{split}
U_s^{\rm scat}&\approx\sum_S\int\ud^3\tilde{P}(U_S^{\rm back}|U_s^{\rm scat})u_S(P)e^{-iPx} \\
V_r^{\rm scat}&\approx\sum_R\int\ud^3\tilde{Q}(V_R^{\rm back}|V_r^{\rm scat})v_R(Q)e^{iQx} \;.
\end{split} 
\ee
An example illustrating this suppression is shown in Fig.~\ref{fig:inner_products}.
In fact, we have already neglected terms due to $|(U|V)|\ll1$ at the starting point~\eqref{M_BW} (see~\cite{unstableVacuumBook,Torgrimsson:2025ihd}), so if using~\eqref{B_super} instead of~\eqref{UU_VV_super} were to give a large difference in the final result for the probability, then we would anyway not be able to trust that difference as being physical without a more careful analysis. However, even though the difference may not be physical and even though we assume that we are in a regime where it is anyway negligible, it can nevertheless be useful to use the full superposition~\eqref{B_super}, because it allows us to check that the numerical implementation of this approach is independent, up to the numerical precision, of the choice $t_{\rm min}$ or $x^\LCm_{\rm min}$ (as long as $A_\mu\approx0$ for $t<t_{\rm min}$ or $x^\LCp<x^\LCp_{\rm min}$), which is a nontrivial check since the $\mathcal{I}$ and $\mathcal{P}$ terms do separately depend on $t_{\rm min}$ or $x^\LCm_{\rm min}$, and they are calculated using very different methods. However, to keep the notation simple, we will assume~\eqref{UU_VV_super} below.   

The integrals over $\mathcal{P}$ can now be performed analytically. In the light-front form we have
\be\label{dx_P2}
\int_{\mathcal{P}_2}\ud^4x e^{i\Delta x} = (2\pi)^3\delta^3(\Delta_{\LCp,\LCperp})\frac{e^{i\Delta_\LCm x^\LCm_{\rm min}}}{2i\Delta_\LCm}
\ee
and
\be\label{dx_P1}
\int_{\mathcal{P}_1}\ud^4x e^{i\Delta x}=(2\pi)^3\delta^2(\Delta_\LCperp)\tilde{\delta}(\Delta_\LCm)\frac{e^{i\Delta_\LCp x^\LCp_{\rm min}}}{2i\Delta_\LCp} \;,
\ee
where a factor of $1/2$ comes from the Jacobian $\ud t\ud z=\ud x^\LCp\ud x^\LCm/2$,
\be
\Delta_\mu = P_\mu + Q_\mu - l_\mu 
\ee
and
\be\label{tilde_delta}
\tilde{\delta}(\Delta_\LCm)=\frac{e^{i\Delta_\LCm x^\LCm_{\rm max}}-e^{i\Delta_\LCm x^\LCm_{\rm min}}}{2\pi i\Delta_\LCm} \;.
\ee
The corresponding expressions for $\mathcal{P}'_1$ and $\mathcal{P}'_2$ are obtained by replacing $\pm\leftrightarrow\mp$.

\begin{widetext}
Then
\be\label{M_scat_scat_P_2}
M_{\rm scat, scat}^{\mathcal{P}_2}=\int_{\mathcal{P}_2}\ud^4x\,\bar{U}_{\rm scat}\slashed{\epsilon}e^{-ilx}V_{\rm scat}
=\sum_{SR}\int\ud^3\tilde{P}(U_s^{\rm scat}|U_S^{\rm back})(V_R^{\rm back}|V_r^{\rm scat})
\bar{u}_S\slashed{\epsilon}v_R\frac{e^{i\Delta_\LCm x^\LCm_{\rm min}}}{4iQ_\LCp\Delta_\LCm}\theta(Q_\LCp) \;,
\ee
where the delta function in~\eqref{dx_P2} has been used to perform the $Q_{\LCperp,\LCp}$ integral, so $Q_{\LCperp,\LCp}=(l-P)_{\LCperp,\LCp}$. The step function comes from the integration measure~\eqref{Lorentz_inv_measure} and gives the restricted integration range $0<P_\LCp<l_\LCp$. Similarly,
\be\label{M_back_scat_P_2}
M_{\rm back, scat}^{\mathcal{P}_2}=\int_{\mathcal{P}_2}\ud^4x\,\bar{U}_{\rm back}\slashed{\epsilon}e^{-ilx}V_{\rm scat}
=\sum_R(V_R^{\rm back}|V_r^{\rm scat})
\bar{u}_s\slashed{\epsilon}v_R\frac{e^{i\Delta_\LCm x^\LCm_{\rm min}}}{4iQ_\LCp\Delta_\LCm}\theta(Q_\LCp) 
\qquad
Q_{\LCperp,\LCp}=(l-p)_{\LCperp,\LCp} 
\ee
and
\be\label{M_scat_back_P_2}
M_{\rm scat, back}^{\mathcal{P}_2}=\int_{\mathcal{P}_2}\ud^4x\,\bar{U}_{\rm scat}\slashed{\epsilon}e^{-ilx}V_{\rm back}
=\sum_S(U_s^{\rm scat}|U_S^{\rm back})
\bar{u}_S\slashed{\epsilon}v_r\frac{e^{i\Delta_\LCm x^\LCm_{\rm min}}}{4iP_\LCp\Delta_\LCm}\theta(P_\LCp) 
\qquad
P_{\LCperp,\LCp}=(l-q)_{\LCperp,\LCp} \;.
\ee
\end{widetext}
These three contributions are similar to the $\mathcal{P}_{\rm IF}$ terms in the instant form (which are denoted by $M_{a,b}^{\rm past}$ in~\cite{Torgrimsson:2025ihd}).  
% We can split them into six terms using
% \be\label{Delta_principal_value}
% \frac{1}{i(\Delta_\LCp-i\delta)} = -i\text{p.v.}\frac{1}{\Delta_\LCp} + i\pi\delta(\Delta_\LCp) \;,
% \ee
% and then the three terms coming from the delta function can be combined with $M_{a,b}^{\mathcal{P}'_2}$, which gives
% \be
% e^{i\Delta_\LCm x^\LCm_{\rm min}}\to\frac{1}{2}\left(e^{i\Delta_\LCm x^\LCm_{\rm min}} + e^{i\Delta_\LCm x^\LCm_{\rm max}}\right)\;.
% \ee

Now in the light-front form we have three additional contributions coming from the second exterior region, $\mathcal{P}_1$. Before we write them down, we first note that, since we are anyway boosting from the lab frame, where the particles have high energy, to a new frame where they have low energy, we might as well rotate the axes too, so that the photon momentum is parallel to the $z$ axis,
\be\label{photon_frame}
\begin{split}
l_\LCm &= \frac{1}{2}(l_0 - l_3) = l_0 = l^3 >0 \\
l_\LCp &= l_\LCperp=0 \;.
\end{split}
\ee
In this frame, \eqref{M_scat_scat_P_2}, \eqref{M_back_scat_P_2} and~\eqref{M_scat_back_P_2} vanish because
\be
\theta(-P_\LCp)=\theta(-p_\LCp)=\theta(-q_\LCp)=0 \;.
\ee
Moreover, we do not need to worry about a potential $1/\Delta_\LCp$ singularity in~\eqref{dx_P1} because $\Delta_\LCp=P_\LCp+Q_\LCp>0$ for massive particles. While we can still have $\Delta_\LCm=0$, the numerator in~\eqref{tilde_delta} cancels the $1/\Delta_\LCm$ singularity. 
The following expressions are therefore numerically well behaved,
\begin{widetext}
\be\label{M_scat_scat_P_1}
M_{\rm scat, scat}^{\mathcal{P}_1}=\sum_{SR}\int\frac{\ud^2P_\LCperp}{(2\pi)^2}\int_0^\infty\frac{\ud P_\LCm}{2\pi 2P_\LCm}\frac{\ud Q_\LCm}{2\pi 2Q_\LCm}2\pi\tilde{\delta}(\Delta_\LCm)(U_s^{\rm scat}|U_S^{\rm back})(V_R^{\rm back}|V_r^{\rm scat})
\bar{u}_S\slashed{\epsilon}v_R
\frac{e^{i\Delta_\LCp x^\LCp_{\rm min}}}{2i\Delta_\LCp} 
\bigg|_{Q_\LCperp=-P_\LCperp} \;,
\ee
\be\label{M_back_scat_P_1}
M_{\rm back, scat}^{\mathcal{P}_1}=\sum_R\int_0^\infty\frac{\ud Q_\LCm}{2\pi 2Q_\LCm}2\pi\tilde{\delta}(\Delta_\LCm)(V_R^{\rm back}|V_r^{\rm scat})
\bar{u}_s\slashed{\epsilon}v_R
\frac{e^{i\Delta_\LCp x^\LCp_{\rm min}}}{2i\Delta_\LCp}
\bigg|_{Q_\LCperp=-p_\LCperp}\;,
\ee
\be\label{M_scat_back_P_1}
M_{\rm scat, back}^{\mathcal{P}_1}=\sum_S\int_0^\infty\frac{\ud P_\LCm}{2\pi 2P_\LCm}2\pi\tilde{\delta}(\Delta_\LCm)(U_s^{\rm scat}|U_S^{\rm back})
\bar{u}_S\slashed{\epsilon}v_r
\frac{e^{i\Delta_\LCp x^\LCp_{\rm min}}}{2i\Delta_\LCp} 
\bigg|_{P_\LCperp=-q_\LCperp}\;.
\ee
\end{widetext}

For large $x^\LCm_{\rm max}-x^\LCm_{\rm min}$, $\tilde{\delta}(\Delta_\LCm)$ act as a regularized $\delta(\Delta_\LCm)$. So if we choose a very large $x^\LCm_{\rm max}-x^\LCm_{\rm min}$, then we could replace $\tilde{\delta}(\Delta_\LCm)$ with $\delta(\Delta_\LCm)$ and use it to perform the $P_\LCm$ or $Q_\LCm$ integrals in~\eqref{M_scat_scat_P_1}, \eqref{M_back_scat_P_1} and~\eqref{M_scat_back_P_1}. Simply increasing the $x^\LCm_{\rm max}-x^\LCm_{\rm min}$ to achieve this might make the overall computation harder, though, since we would then be increasing the size of $\mathcal{I}$, i.e. the size of the domain over which we have to find the wave functions numerically. However, the natural size of $\mathcal{I}$ scales as 
\be
x^\LCm_{\rm max}-x^\LCm_{\rm min}=\frac{1}{\omega_\LCm}(\hat{x}^\LCm_{\rm max}-\hat{x}^\LCm_{\rm min})=\mathcal{O}(\omega_\LCm^{-1}) \;.
\ee
As explained around~\eqref{frequency_hierarchy}, it is quite natural for $\omega_\LCm$ to be much smaller than the other frequencies in the boosted frame, so replacing $\tilde{\delta}(\Delta_\LCm)$ with $\delta(\Delta_\LCm)$ can be a good approximation even without having to increasing the size of $\mathcal{I}$ beyond the minimum size necessary to cover the region where $A_\mu\ne0$. 

An efficient approach for performing these light-front longitudinal momentum integrals is to use the double exponential approach~\cite{DE:2001}. We first change integration variable from $P_\LCm$ to $s$ as
\be
P_\LCm = \exp\left(a\sinh s\right) \;,
\ee
where $a$ is a constant which we can somewhat arbitrarily choose to be $a=1.5$. Then
\be
\int_0^\infty\frac{\ud P_\LCm}{P_\LCm}f(P_\LCm)=a\int_{-\infty}^\infty\ud s\cosh(s) f\left(\exp\left[a\sinh s\right]\right) \;.
\ee
Notice that the $1/P_\LCm$ singularity disappeared, and the $s$ integrand decays (doubly) exponentially fast at both ends, so it can be efficiently performed using the trapezoidal rule. 

For the photon polarization vector, we can in general choose a lightfront gauge, $\epsilon_\LCm=0$, and then $l\epsilon=0$ implies 
$\epsilon_\LCp=l_\LCperp\epsilon_\LCperp/(2l_\LCm)$. But in the frame~\eqref{photon_frame} this reduces to
\be
\epsilon_\mu = \left(0,\cos(\rho/2),\sin(\rho/2)e^{i\lambda},0\right) \;,
\ee
where $\rho$ and $\lambda$ are some arbitrary real constants. The spinor structure in $M$ becomes particularly simple
\be
\bar{\psi}\slashed{\epsilon}\psi'=i\epsilon_\LCperp\left[\varphi\sigma_\LCperp\phi'-\phi\sigma_\LCperp\varphi'\right] \;.
\ee

\begin{figure}
    \centering
    \includegraphics[width=.85\linewidth]{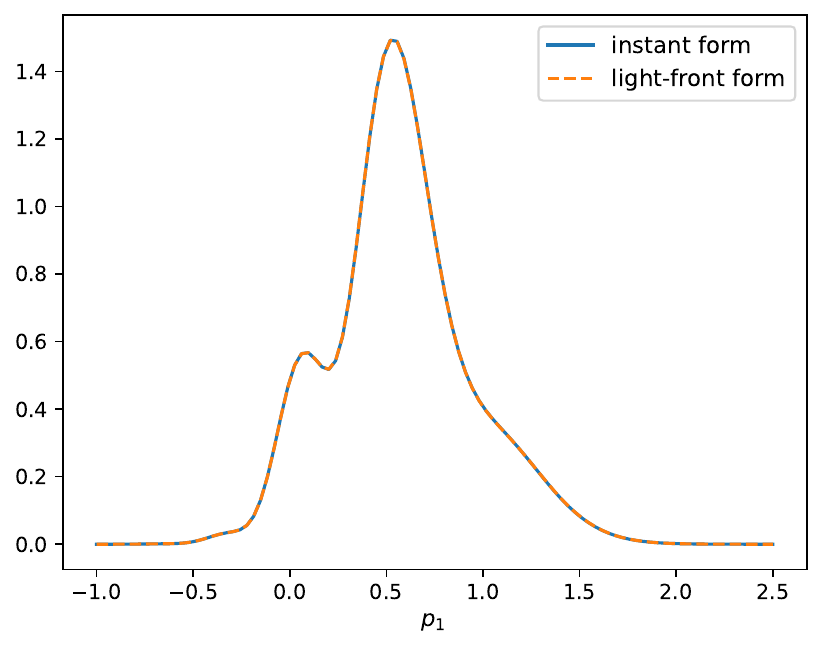}
    \includegraphics[width=.85\linewidth]{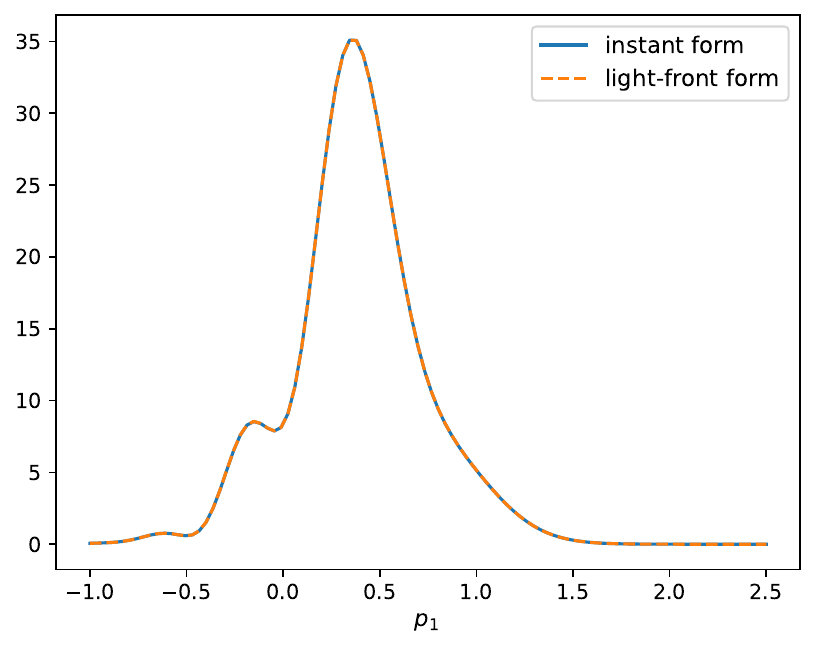}
    \caption{Probability of nonlinear Breit-Wheeler pair production for $A_1(t,z)=\exp(-[\omega t]^2-[\omega z]^2)$ in the first plot and $A_1(t,z)=\exp(-[\omega t]^2-[\omega z]^2-[\omega x]^2)$ in the second plot, with $\omega=1/4$. The observed final-state electron and positron momenta are given by $(p^1,p^2,p^3)=(-p_1,0,0.6)$ and $(q^1,q^2,q^3)=(p_1,0,0.6)$, and the photon momentum is $(k^1,k^2,k^3)=(0,0,1.2)$. The results have been averaged over the photon polarization and summed over the electron and positron spins, and with the spinors normalized as in~\eqref{Lorentz_inv_norm}, we have included factors of $1/(2p_0)$ and $1/2q_0$ as $\sum|M|^2/(2[2p_0][2q_0])$. Other overall factors, such as the fine structure constant $\alpha$, have not been included, as no photon-wave packet has anyway been included.}
    \label{fig:IF_vs_LF_BW}
\end{figure}

\subsection{Example}

To test the light-front approach developed above, we consider an example for which we can use either the light-front or the instant form.
Fig.~\ref{fig:IF_vs_LF_BW} demonstrates good agreement for both a 2D and 3D example, $A_\mu(t,z)$ and $A_\mu(t,x,z)$. We have also verified agreement for a 4D background (see~\cite{GTGitHub}), although only for a single momentum point. 

In 4D, however, greater care is needed to keep memory usage under control, even when running the code on an A100 GPU with 80 GB of memory. For a single choice of external momenta $(k,p,q)$, the only memory-related issue we encountered arose when evaluating~\eqref{M_scat_scat_P_1}. This was resolved simply by splitting the evaluation of the $P_\LCm$ and $Q_\LCm$ integrands into smaller batches. The same strategy can be applied more generally: whenever memory limitations arise, the computation can be split into several batches. This naturally increases the computation time but, importantly, does not prevent the calculation from being carried out. Since our recent access to Colab's A100 GPUs has been limited, we leave further efforts to develop a more memory-efficient implementation for future work.         

The results in this paper can be reproduced using a Jupyter notebook at~\cite{GTGitHub}.

\section{Conclusions}

We have shown how to formulate the scattered-wave-function (SWF) approach in light-front form. This allows us to change variables so that no large factors prevent a numerical computation, which would be a problem if one attempts to use the instant form for high-energy particles. With SWF on the light front, we can now go beyond the standard plane-wave approximation, which is used in almost all studies of interactions between high-energy particles and high-intensity lasers. 

In this study we have assumed that $a_0=\mathcal{O}(1)$, or, more precisely, that $a_0$ is not large enough to cause additional large factors in the numerics. The present approach still allows us to treat particles that have their trajectories significantly bent away from straight lines by the background field, provided that the induced transverse momentum shift is not large; i.e. a single boost should still make all momenta $\mathcal{O}(1)$ through out the interaction region.

A natural next step is to try to find more general, curvilinear coordinate transformations that allow us to transform away large momentum factors even when the large momentum direction may be different in different parts of the interaction region. Additionally, in this paper we have factored out a rapidly varying phase as $U=e^{-ipx}\hat{U}$. In more general cases, it may prove useful to factor out a WKB-like phase as $U=e^{-ipx-iS(x)}\hat{U}$.

\acknowledgements

The author is supported by Olle Engkvists Stiftelse.

\appendix

\section{Transformations}\label{Transformations section}

As several of the ideas in the main text can be generalized to curvilinear coordinates and curved spacetimes, we will allow for such cases in this appendix.
We use the following convention for Minkowski metric, Christoffel symbols, Riemann tensor, Ricci tensor and Ricci scalar: 
\be
\begin{split}
\eta_{\mu\nu}&=\text{diag.}(1,-1,-1,-1) \qquad
g=-\text{det }g_{\mu\nu}>0 \\
\Gamma^\rho_{\mu\nu}&=\frac{1}{2}g^{\rho\sigma}(g_{\sigma\mu,\nu}+g_{\sigma\nu,\mu}-g_{\mu\nu,\sigma}) \\
R^\mu_{\alpha\beta\gamma}&=\Gamma^\mu_{\alpha\gamma,\beta}-\Gamma^\mu_{\alpha\beta,\gamma}
+\Gamma^\mu_{\beta\rho}\Gamma^\rho_{\alpha\gamma}-\Gamma^\mu_{\gamma\rho}\Gamma^\rho_{\alpha\beta} \\
R_{\mu\alpha\beta\gamma}&=g_{\mu\nu}R^\nu_{\alpha\beta\gamma} \\
R_{\mu\nu}&=R^\rho_{\mu\nu\rho}
\qquad
R=g^{\mu\nu}R_{\mu\nu} \;.
\end{split}
\ee
We assume that it is possible to choose coordinates so that 
\be
\lim_{x^\mu\to\pm\infty}g_{\mu\nu}\to\eta_{\mu\nu}
\ee
in any asymptotic spacetime direction.

For the Dirac equation we also need the tetrad and spin connection (see e.g.~\cite{Parker:2009uva}),
\be
\begin{split}
g_{\mu\nu}(x)&=e^a{}_\mu(x)\eta_{ab}e^b{}_\nu(x) \\
e^\mu{}_a e^a{}_\nu&=\delta^\mu_\nu
\qquad
e^a{}_\mu e^\mu{}_b=\delta^a_b \\
\omega_\mu{}^a{}_b&=e^a{}_\lambda\left[\partial_\mu e^\lambda{}_b+\Gamma^\lambda_{\mu\nu}e^\nu{}_b\right] \;,
\end{split}
\ee
where spacetime indices and local Lorentz indices are distinguished as
\be
\begin{aligned}
\mu&=0,1,2,3 &\qquad a&=\hat{0},\hat{1},\hat{2},\hat{3} \\
i&=1,2,3 &\qquad \hat{i}&=\hat{1},\hat{2},\hat{3} \;.
\end{aligned}
\ee
To simplify the notation, we write
\be
g_{\mu\nu}\to{\bf g} \qquad e^a{}_\mu\to{\bf e}
\qquad \omega_\mu{}^a{}_b\to{\bm\omega}_\mu \;,
\ee
so that
\be
{\bf g}={\bf e}^T{\bm\eta}{\bf e}\qquad
{\bm\omega}_\mu={\bf e}[\partial_\mu+{\bm\Gamma_\mu}]{\bf e}^{-1} \;.
\ee
The Dirac equation is given by
\be\label{Dirac1}
(i\gamma^\mu D_\mu-1)\psi=0 \;,
\ee
where the covariant derivative includes the EM field and the spin connection,
\be\label{covariantDer}
D_\mu=\partial_\mu-\frac{i}{4}\omega_{\mu ab}\sigma^{ab}+iA_\mu
\qquad
\sigma^{ab}=\frac{i}{2}[\gamma^a,\gamma^b] \;,
\ee
and the two different sets of gamma matrices are related as
\be
\{\gamma^a,\gamma^b\}=2\eta^{ab}
\quad
\gamma^\mu=e^\mu_a\gamma^a
\quad
\{\gamma^\mu,\gamma^\nu\}=2g^{\mu\nu} \;.
\ee

For numerical computation, it is convenient to rewrite the Dirac equation as
\be\label{dt_Dirac}
\begin{split}
\partial_t\psi&=-\left[iA_0+\alpha^k(\partial_k+iA_k)+W\right]\psi \\
\alpha^k&=\frac{1}{g^{00}}\gamma^0\gamma^k \\
W&=\frac{1}{4g^{00}}\omega_{abc}\gamma^0\gamma^a\gamma^b\gamma^c+\frac{i}{g^{00}}\gamma^0 \;.
\end{split}
\ee

There are three general symmetries (see~\cite{Finster:1997gn,Weldon:2000fr,Gies:2013noa} for more general spin-base symmetries) that we can use to transform the Dirac equation into a version that is easier to solve, either aproximately or numerically:

\begin{itemize}
\item $U(1)$ gauge transformation:
\be\label{gauge1}
\begin{split}
\psi&=e^{-i\lambda}\tilde{\psi} \\
A_\mu&=\tilde{A}_\mu+\partial_\mu\lambda \;.
\end{split}    
\ee

\item General coordinate transformation (diffeomorphism):
\be\label{general_transform}
\begin{split}
\frac{\partial\tilde{x}^\mu}{\partial x^\nu}&={\Lambda^\mu}_\nu(x)\to{\bm\Lambda} \\
{\bf g}&={\bm\Lambda}^T\tilde{\bf g}{\bm\Lambda} \qquad 
{\bf e}=\tilde{\bf e}{\bm\Lambda} \\
\Gamma^\rho_{\mu\nu}&={(\Lambda^{-1})^\rho}_\sigma\left[\tilde{\Gamma}^\sigma_{\alpha\beta}{\Lambda^\alpha}_\mu{\Lambda^\beta}_\nu+\frac{\partial^2\tilde{x}^\sigma}{\partial x^\mu\partial x^\nu}\right] \\
{\bm\omega}_\mu&={\Lambda^\nu}_\mu\tilde{\bm\omega}_\nu \qquad
A_\mu={\Lambda^\nu}_\mu\tilde{A}_\nu \;.
\end{split}
\ee
Under this transformations, 
\be
\slashed{D}=\gamma^a e^\mu{}_a D_\mu=\gamma^a\tilde{e}^\mu{}_a\tilde{D}_\mu=\tilde{\slashed{D}} \;,
\ee
so the Dirac field transforms as a scalar
\be
\tilde{\psi}(\tilde{x})=\psi(x[\tilde{x}]) \;.
\ee

\item Local Lorentz transformation:
\be\label{local_lorentz_transform}
\begin{split}
\psi&=S^{-1}\tilde{\psi} \\
{\bm\omega}_\mu&={\bm\Lambda}^{-1}[\tilde{\bm\omega}_\mu+\partial_\mu]{\bm\Lambda} \\
{\bf e}&={\bm\Lambda}^{-1}\tilde{\bf e} \;,
\end{split}
\ee
where $\Lambda^a{}_b(x)\to{\bm\Lambda}(x)$ is restricted by
\be
{\bm\Lambda}^T{\bm\eta}{\bm\Lambda}={\bm\eta} 
\ee
and $S$ is defined by
\be\label{S_define}
\Lambda^a{}_b(x)\gamma^b=S^{-1}\gamma^a S \;,
\ee
with the solution ($\Omega^a{}_b(x)\to{\bm\Omega}(x)$)
\be
S=\exp\left(\frac{1}{8}\Omega_{ab}[\gamma^a,\gamma^b]\right)
\qquad
{\bm\Lambda}=e^{\bm\Omega} \;.
\ee

\end{itemize}

If we start in Minkowski spacetime with ${\bf e}={\bf 1}$ and make an ordinary Lorentz transformation, $\tilde{x}^\mu=\Lambda^\mu{}_\nu x^\nu$ with constant $\Lambda^\mu{}_\nu$, then~\eqref{general_transform} gives ${\bf e}_{(1)}={\bm\Lambda}^{-1}$. If we combine this with a local Lorentz transformation~\eqref{local_lorentz_transform} with the same ${\bm\Lambda}$, we then have ${\bf e}_{(2)}={\bm\Lambda}{\bf e}_{(1)}={\bf 1}$. So if one wants to keep ${\bf e}=1$ then the coordinate transformation given by an ordinary Lorentz transformation has to be combined with a local Lorentz transformation of the spinors, which is the more familiar textbook treatment of QFT in flat space time.    

A proper and orthochronous Lorentz transformation can be decomposed into a boost and a rotation,
\be
{\bm\Lambda}^T{\bm\eta}{\bm\Lambda}={\bm\eta}
\qquad
\to
\qquad
{\bm\Lambda}={\bf B}\cdot{\bf R} \;.
\ee
The boost part $B^\mu{}_\nu\to{\bf B}$ can be expressed in terms of an on-shell 4-momentum vector $(B^0,B^1,B^2,B^3)=(B_0,-B_1,-B_2,-B_3)$ with $B_0=\sqrt{1+B_1^2+B_2^2+B_3^2}$ as
\be\label{B_mu_nu}
\begin{split}
B^0{}_0&=B_0
\qquad
B^i{}_0=B^0{}_i=B_i \\
B^i{}_j&=\delta_{ij}+\frac{B_i B_j}{1+B_0} 
\;,
\end{split}
\ee
which by definition takes $B^\mu$ to its rest frame,
\be
B^\mu{}_\nu B^\nu=(1,{\bf 0}) \;.
\ee
The rotation part can be expressed in terms of a unit vector ${\bf n}=(n^1,n^2,n^3)$ and an angle $\varphi$ as
\be
\begin{split}
R^0{}_0&=1
\qquad
R^i{}_0=R^0{}_i=0 \\
R^i{}_j&=\cos\varphi\,\delta_{ij}+[1-\cos\varphi]n^i n^j-\sin\varphi\,\epsilon_{ijk}n^k \;.
\end{split}
\ee
The spinor matrix in~\eqref{S_define} can then be exressed as
\be
S(\Lambda)=S_B S_R \;,
\ee
where
\be
S_B=\frac{1+\gamma^0\slashed{B}}{\sqrt{2(1+B_0)}}
\ee
and
\be
S_R=\cos\frac{\varphi}{2}+\sin\frac{\varphi}{2}(n^1\gamma^2\gamma^3+n^2\gamma^3\gamma^1+n^3\gamma^1\gamma^2) \;.
\ee

If $u(p)$ is an electron spinor before the transformation ($\slashed{p}u=u$), then the transformed spinor $\tilde{u}=S_Bu$, with $B^\mu=p^\mu$, satisfies the free Dirac equation for a particle at rest, 
\be
(\gamma^0-1)\gamma^0\tilde{u}=0  \;.
\ee

\bibliography{bib}
\end{document}